\documentclass[11pt]{article}

\usepackage[T1]{fontenc}
\usepackage[utf8]{inputenc}
\usepackage{lmodern}
\usepackage[a4paper,margin=2.5cm]{geometry}

\usepackage{amsmath,amssymb,bm}
\newcommand{\bs}[1]{\boldsymbol{#1}}

\usepackage{setspace}
\usepackage{graphicx}
\usepackage{booktabs}
\usepackage{cancel}

\usepackage[round]{natbib}
\allowdisplaybreaks

\usepackage{authblk}
\usepackage[colorlinks=true,allcolors=blue]{hyperref}

\title{Bayesian nonparametric clustering of streaming football data}
\author[1]{Paolo Manildo\thanks{\texttt{paolo.manildo@phd.unipd.it}}}
\author[1]{Amerigo Novaro\thanks{\texttt{amerigo.novaro@phd.unipd.it}}}
\affil[1]{Department of Statistical Sciences, University of Padua, Italy}
\date{}

\begin{document}
\maketitle

\begin{abstract}
Location and frequency of ball passes during football matches can be used to characterize teams' playing style, which we model using a Bayesian nonparametric framework for clustering of spatial count data. Each team performance is synthesized through a spline basis reconstruction of the latent random field underlying the number of passes across the pitch, and the set of coefficients for each team performance is modeled using a Dirichlet process mixture model. The recursive updating property of the Bayesian posterior distribution is exploited to manage a stream of data, allowing new observations to be either assigned to existing clusters or to form new ones. A mean field variational Bayes algorithm is developed for computational efficiency. The method is illustrated through a simulation study and applied to football data. The resulting clusters are used to characterize diverse playing styles and to understand which characteristics of a specific team are related to them.
\end{abstract}


\section{Introduction}
Football analytics has become increasingly relevant for clubs, analysts and journalists, and it focuses on monitoring data about the evolution of matches and teams. The growing availability of information on live event and tracking data favored the development of more detailed methodologies to describe matches, and some metrics, such as \textit{expected goals} \citep{rathke2017examination}, have entered the common vocabulary of football discussion. Moreover, football has undergone a continuous tactical evolution and analyzing performance data from both the team itself and its opponents can help identify strengths and weaknesses and guide adjustments to the team's playing style.

A simple and informative way to describe a team's playing style is to monitor where and how often it passes the ball. Two teams with the same number of passes may display very different approaches:  one may favor wing play, concentrating touches near the sidelines, while another, closer to the so-called \textit{tiki-taka} style, may occupy the pitch more uniformly, with a predominance of central play. The total number of passes can also be indicative of playing style, as a low number of passes may reflect limited ball possession, with a preference for direct play and counterattacks. These features also depend on the opponent: a mid-table team is more likely to control the game against weaker sides, whereas the dynamic may reverse against top teams.

Bayesian statistics has been exploited in sports analysis for handling complex data and incorporating prior information \citep{santos2019bayesian}. For football analytics it has been used in modeling frameworks for tracking data \citep{schiavon2021bayesian}, for treating data about on-ball events \citep{decroos2020soccermix} and for monitoring player abilities \citep{whitaker2021bayesian}. Focusing on the analysis of the style of playing, match information has been treated as passing networks \citep{pena2012network, gyarmati2014searching, diquigiovanni2019analysis}, or considering the precise location and the spatial patterns of tracking and event data \citep{bialkowski2014large, amezouwui2025model}. However, there is no strict definition of the playing styles based on event data. There is no pre-specified number of groups and some teams could also adopt different styles over an entire match (or an entire season). For this reason, a clustering procedure with a given number of clusters provides a single partition of a collection of matches and could be limiting to describe the different playing styles. Moreover, the styles of playing can evolve over time, with innovative tactical approaches adopted going forward in a season. In this paper, we evaluate the style of playing based on the passes made by a team during the match and we consider them as the realization of a latent random field over the pitch. More precisely, the frequency and the location of the passes describe how and where the teams are having the possession of the ball. This idea of spatial models approximated through the location of events is considered similarly for basketball in \citet{miller2014factorized}, where they evaluate the shooting intensities.

In the present work, we approximate the style of play on the field through a spline basis expansion, so that each team performance can be summarized by a vector of coefficients. This procedure transforms an otherwise high-dimensional problem into a lower-dimensional, more tractable one.
Next, to capture the heterogeneity in the diverse playing styles, we model these coefficients through a Dirichlet process mixture \citep{ferguson1973, antoniak1974, escobar1995}. In this way, we do not impose a priori a precise number of playing styles, but infer it from the data. Furthermore, having assigned to each team performance a probability distribution over the inferred playing styles, rather than just a cluster assignment, is useful in situations where performances share features of more than one style. 

Sports performance data are continuously available and arrive in a steady stream, as matches in modern football are played weekly, if not daily, when considering both European competitions and senior international fixtures.
Therefore, the statistical methodology should be suited to quickly handling new data to be evaluated against existing clusters and should allow for the creation of new clusters if atypical matches with new characteristics appear. To this end, we exploit a recursive updating idea of the Bayesian posterior, consistent with streaming variational approaches \citep{broderick2013streaming, lin2013online} and with recent sequential methods for football data \citep{nipoti2025expected}. Thus, we develop a mean field variational inference algorithm \citep{blei2006variational} that makes the procedure fast enough for routine use.

Our contribution is both methodological and applied. From a methodological point of view, we propose a method for the streaming clustering of spatial count data, exploiting a functional representation of the latent intensity, with a Bayesian nonparametric mixture and a fast variational updating scheme. From an applied point of view, we characterize the different styles of playing across heterogeneous competitions in recent years, including both club and national team matches as well as matches of both men and women, proposing a method that can be updated for incoming matches. The paper is organized as follows. Section~\ref{sec:data} describes the data, and Section~\ref{sec:model} presents the model and the variational streaming algorithm, with detailed computations reported in the Supplementary Material. Section~\ref{sec:simulation} reports a simulation study, Section~\ref{sec:application} presents the application to football data, and Section~\ref{sec:discussion} concludes with a discussion and directions for future work.

\section{Data}
\label{sec:data}
The purpose of this work is to evaluate a team’s spatial arrangement and playing characteristics in individual matches; to this end, passing information is used as a proxy for such behavior. The data used in this study are publicly available from \citet{StatsBombOpenData} Open Data and were accessed and processed using the \texttt{R} package \texttt{StatsBombR} \citep{YamStatsBombR}, which provides an interface to retrieve detailed event data for football matches. More precisely, these datasets consist of objects containing instantaneous and spatially localized information: for each match, data are available on multiple events occurring throughout the whole match, including the exact moment at which each event occurred and the exact location on the pitch where it took place. Since we aggregate the passes over the match, we ignore the information about the timing of the single events. The dataset includes $3424$ matches, including both club and international competitions and involving both men's and women's matches. However, StatsBomb Open Data do not form a random sample of matches, since seasons, competitions and teams are selected by the provider and some teams are recorded more frequently. This limitation should be considered when interpreting the results of the clustering.

\begin{figure}[t]
    \centering
    \includegraphics[width=\textwidth]{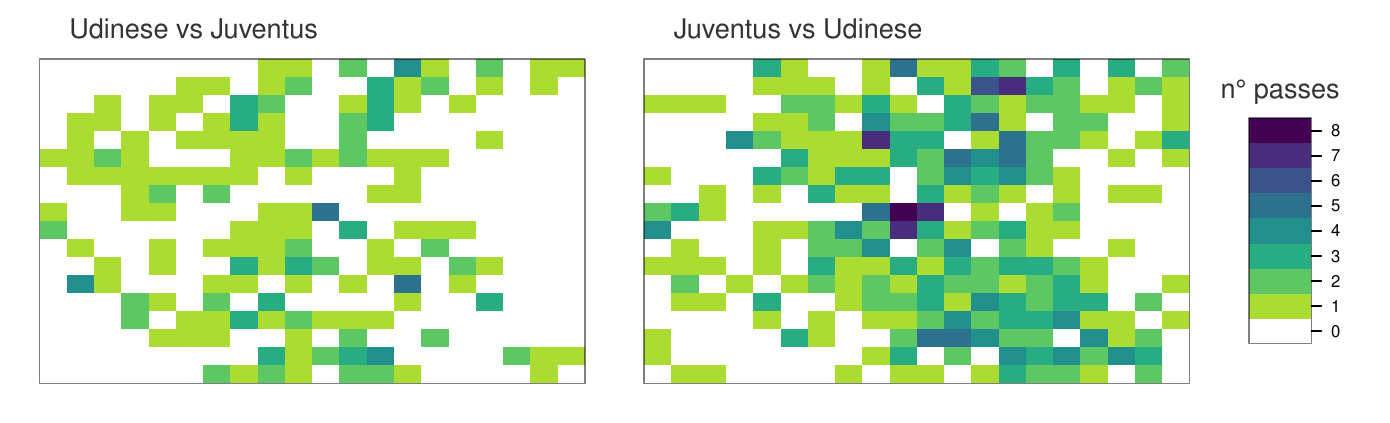}
    \caption{Heatmaps of the passes of Juventus (\textit{home team, left}) and Udinese (\textit{away team, right}) in their Serie A 2021/2022 match. In both panels, each team attacks from left to right and the horizontal axis corresponds to the length of the pitch.}
    \label{fig:intro}
\end{figure}

To study how teams tactically approach a match, we discretized the football pitch into a grid of $N_r \times N_c$ cells, with $N_r = 18$ and $N_c = 20$ ($18$ along the width and $20$ along the length of the pitch), so that each cell covers an area of approximately $3.8\times 5.2$ meters on a standard pitch of $105 \times 68$ meters. Within each cell, passing information is summarized by raw counts. The grid resolution was chosen to be fine enough to preserve the spatial information of each match. That is, our data consist of, for each grid cell, the number of passes originating from that specific cell during the whole match. All passes are considered (including also the set pieces) and the pitch is oriented so that every team attacks from left to right. Since teams switch sides at halftime, the grid was inverted after the first half to ensure a consistent interpretation of the data. Hence, each match provides two statistical observations, one for each team. As an illustrative example, in Figure~\ref{fig:intro} we show a graphical representation of two statistical units, obtained through the operations just described, which correspond to a Serie A 2021/2022 match between Juventus and Udinese.
One can observe how the grid reflects a general spatial organization on the pitch, displaying a C-shaped structure: more centrally concentrated play in the defensive phase and a progressive spread toward the wings when advancing into the opponent’s half. The two heatmaps also reveal differences both in terms of volume (Udinese shows a lower average number of passes per cell) and in terms of positioning (given a similar overall shape, Juventus exhibits a denser semicircular pattern shifted more toward the right side).

By also examining other heatmaps, an exploratory analysis reveals that, in general, two main aspects characterize a team’s tactical approach:
\begin{enumerate}
    \item the \textbf{position} of passes: how much the usual structure is shifted toward the opponent's half, how dense the wings are compared to the center, and how play is built from the defense (e.g., how quickly the ball is moved to the flanks);
    \item the \textbf{frequency} of passes: a lower volume may indicate reduced ball possession and a playing style more oriented toward long balls and counterattacks.
\end{enumerate}
Additional contextual features that could also be included are available in the \texttt{StatsBombR} datasets, such as the type of competition (club or international), the country in which the match is played, the gender of the players or the relevant football season. We have not included these aspects in our model, which remains an unsupervised learning algorithm, described in Section~\ref{sec:model}. However, we have used them in Section~\ref{sec:application} to post-process the model's output and derive insights into the evolution of teams' playing styles, national peculiarities and the features related to a more defensive approach rather than a tactical plan based on ball possession. 

\section{Methodology}
\label{sec:model}
Let $\mathbf{Y}_i$, for $i = 1, \ldots, n$, be $N_r \times N_c$ count matrices obtained by discretizing a spatial point process over a spatial domain $\mathcal{D}$. The entry $Y_{i,(r,c)}$ represents the number of events recorded during observation $i$ in the grid cell located at row $r$ and column $c$. We represent each $\mathbf{Y}_i$ in vector form using the vectorization operator $\text{vec}(\mathbf{Y}_i)$, which forms a statistical unit, supported on the high-dimensional space $\mathbb{N}^{N_r N_c}$. Such vectors often show significant discrepancies between neighboring cells, caused by fluctuations in the exact event location and by the discretization of the domain. For this reason, the data are first pre-processed through a smoothing procedure, which summarizes each observation through a vector of spline coefficients $\mathbf{b}_i \in \mathbb{R}^{K_s K_t}$, with $K_s \times K_t \ll N_r \times N_c$. Then, a Bayesian nonparametric model \citep[for a review, see][]{hjort2010bayesian} is fitted to the coefficients $\mathbf{b}_1, \ldots, \mathbf{b}_n$ to get a clustering of the observations. Inference is based on a variational approximation of the posterior, which is extended to treat streaming data.
\subsection{Smoothing of the latent field}
Let $\mathcal{D}_{r,c}$ denote the cell at row $r$ and column $c$ resulting from the discretization of $\mathcal{D}$. Assuming that events occur independently within each cell and that simultaneous events have probability zero, the count $Y_{i,(r,c)}$ is assumed to follow a Poisson distribution:
\[
Y_{i,(r,c)} \sim \mathrm{Pois}\left(
\int_{\mathcal{D}_{r,c}} \lambda_i(s,t)\,\mathrm{d}s\,\mathrm{d}t
\right),
\]
where $\lambda_i(s,t)$ denotes a latent intensity field. The integral of this intensity over $\mathcal{D}_{r,c}$ can be approximated by
\[
\int_{\mathcal{D}_{r,c}} \lambda_i(s,t)\,\mathrm{d}s\,\mathrm{d}t
\approx |\mathcal{D}_{r,c}|\exp\left\{x_i(s_r,t_c)\right\},
\]
where $x_i(s,t) = \log \lambda_i(s,t)$ is the latent log-intensity field, $|\mathcal{D}_{r,c}|$ denotes the area of the cell at row $r$ and column $c$, and $(s_r,t_c)$ denotes the coordinates of its center.
We project each log-intensity field onto a tensor product spline subspace \citep[for a reference, see][]{ramsay1997functional}
\begin{equation*}
    x_i(s,t) = \underset{1\times K_s}{\boldsymbol{\Phi}_s(s)^\top}\underset{K_s\times K_t}{\mathbf{B}_i}\underset{K_t\times 1}{\boldsymbol{\Phi}_t(t)} ,\quad i = 1,\dotsc,n
\end{equation*}
where $\boldsymbol{\Phi}_s(s)$ and $\boldsymbol{\Phi}_t(t)$ are vectors of spline basis functions evaluated at $s$ and $t$ respectively. Note that, since $|\mathcal{D}_{r,c}|$ is constant across cells, the term $\log |\mathcal{D}_{r,c}|$ can be absorbed into the intercept.

To simplify notation, we denote by $\boldsymbol{\Phi}_s$ and $\boldsymbol{\Phi}_t$ the matrices whose columns contain the spline basis vectors evaluated at the cell centers $s_1, \ldots, s_{N_r}$ and $t_1, \ldots, t_{N_c}$, respectively.

We denote by $\otimes$ the Kronecker product and let $\mathbf{b}_i = \mathrm{vec}(\mathbf{B}_i)$ represent the vectorized spline coefficient matrix. Accordingly, we fit the following generalized linear model to each observation:
\begin{equation*}
  \text{vec}(\mathbf{Y}_i) \sim \text{Pois}\left(\exp\{(\boldsymbol{\Phi}_t^\top \otimes \boldsymbol{\Phi}_s^\top)\,\mathbf{b}_i\}\right), \quad i = 1,\dotsc, n.
\end{equation*}

A Gaussian prior distribution for each $\mathbf{b}_i$ is used to smooth the bivariate functions by penalizing local differences in their latent fields. For each observation, the optimal degree of smoothing is obtained via Generalized Cross Validation \citep{craven1978gcv}. In this way, the number of basis functions can be chosen to be sufficiently large, since the degree of smoothing is controlled by the selected penalty. Such a specification can be seen as a discretized version of a log-Gaussian Cox process for the event locations \citep{diggle2013statistical}, which is a standard approximation for inference on point processes. Moreover, our choice allows us to work on a common grid and, consequently, each observation is described by the same set of features. This is useful for the subsequent clustering step, which uses as input the estimates of the coefficients. To avoid the typical problems arising in high-dimensional clustering \citep{chandra2023escaping}, we advocate using moderate values of $K_s$ and $K_t$.

\begin{figure}[t!]
    \centering
    \includegraphics[width=\textwidth]{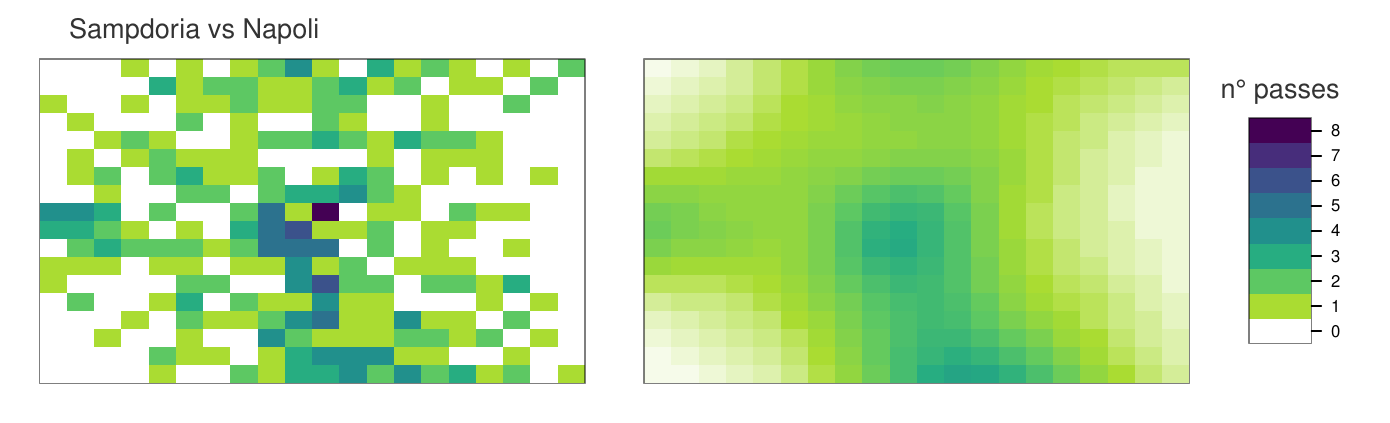}
    \caption{Example of smoothing of a single observation: passes of Sampdoria (home team) in the match against Napoli (Serie A 2015/2016), both considering raw counts (\textit{left}) and smoothed version (\textit{right}). Sampdoria attacks from left to right and both panels share the color scale.}
    \label{fig:smooth}
\end{figure}

Figure~\ref{fig:smooth} illustrates how smoothing works using the Sampdoria vs.\ Napoli match (Serie A 2015/2016) as an example, with $K_s = 8$ and $K_t = 8$. On the left, the raw count matrix obtained from discretization into $18\times20$ cells is reported, while on the right its smoothed counterpart is shown.
For this particular match, one can see that Sampdoria explored only limited areas of the pitch, including, as expected, their own corners and the opponent’s penalty area. The number of passes does not appear particularly high, and the highest pass counts are concentrated just before the halfway line, indicating a generally more defensive approach to the game.

\begin{figure}[b!]
    \centering
    \includegraphics[width=\textwidth]{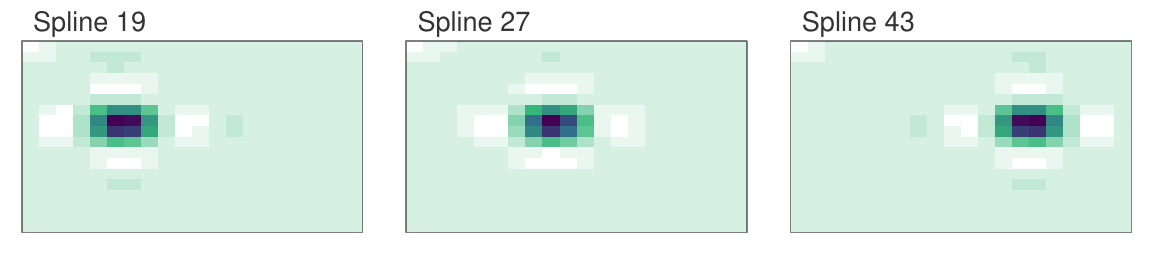}
    \caption{Example of three tensor-product spline bases representing different areas of the football pitch, corresponding to splines 19, 27 and 43 in Table~\ref{tab:Table1}.}
    \label{fig:splines}
\end{figure}

Such an approach is convenient because, in addition to reducing the dimensionality  from $360$ to $64$, the compact support property of spline bases \citep{ramsay1997functional} preserves the interpretation of each coefficient as the local contribution to the log pass rate around a specific area of the pitch, and allows a smooth representation of the phenomenon using a weighted combination of them. To understand the meaning of the field and to highlight why different playing styles can be encoded through different distributions of the coefficients of specific bases, we show in Figure~\ref{fig:splines} three of the $64$ tensor product basis functions. 
We focus on three splines related to the central part of the pitch with respect to the vertical axis, at three different levels along the horizontal one. Each plot shows the expected number of passes associated with a given basis, obtained by assigning value $1$ to the corresponding coefficient in $\mathbf{b}_i$ and $0$ to all others. To facilitate interpretation, the color palette has been rescaled so that minimum values are shown in white and maximum values in dark green.

Table~\ref{tab:Table1} summarizes the empirical mean of the corresponding coefficients for some teams, along with other descriptive characteristics, such as the number of observations in the dataset for each team, the number of home matches and the range of years covered.
\begin{table}[t!]
\centering
\caption{Characteristics of some teams in the dataset, including the number of observations, the range of recorded years, and the mean coefficients of certain splines corresponding to specific areas of the pitch.}
\label{tab:Table1}
\begin{tabular}{lrrrrrc}
\toprule
Team & Spline 19 & Spline 27 & Spline 43 & Obs. & Home & Years \\
\midrule
All teams           & $0.580$ & $0.795$ &  $0.105$ & $6848$ & $3424$ & $1958$--$2025$ \\
Paris Saint-Germain & $1.035$ & $1.593$ &  $0.576$ &   $95$ &   $51$ & $2015$--$2023$ \\
Barcelona           & $0.791$ & $1.418$ &  $0.847$ &  $530$ &  $268$ & $1973$--$2021$ \\
Tottenham Hotspur   & $0.536$ & $0.676$ &  $0.018$ &   $41$ &   $21$ & $2003$--$2021$ \\
Sampdoria           & $0.627$ & $0.901$ &  $0.189$ &   $38$ &   $19$ & $2015$--$2016$ \\
OGC Nice            & $1.038$ & $1.331$ & $-0.018$ &   $42$ &   $21$ & $2015$--$2023$ \\
Bristol City WFC    & $0.290$ & $0.185$ & $-0.236$ &   $56$ &   $27$ & $2018$--$2021$ \\
Getafe              & $0.428$ & $0.533$ & $-0.082$ &   $61$ &   $30$ & $2004$--$2021$ \\
\bottomrule
\end{tabular}
\end{table}
The teams in Table~\ref{tab:Table1} were selected as heterogeneous examples in terms of level, while splines $19$, $27$ and $43$ are the basis functions shown in Figure~\ref{fig:splines}. Teams with higher mean values for spline 43, such as Barcelona and Paris Saint-Germain, tend to play further forward, while Bristol City WFC and Getafe tend to play more in defense. Other teams, such as Sampdoria and Tottenham Hotspur, occupy intermediate positions. Such results are consistent with what we would expect from these teams during the corresponding periods.

\subsection{Dirichlet process mixture} \label{sec:032}
The processed data are the coordinates of each observation in the spline basis representation of the log-intensity. To simplify the notation, we write $\mathbf{b}_i$ for the estimated coefficients obtained from the smoothing, and we denote by $p = K_s \times K_t$ their dimension. The vectorized coefficients are assumed to be exchangeable realizations of multivariate random variables such that, for each of them, the following assumption holds
\begin{equation*}
\begin{aligned}
   &\mathbf{b}_i \mid \boldsymbol{\mu}_i, \boldsymbol{\Sigma}_i \sim \text{N}_p(\boldsymbol{\mu}_i, \boldsymbol{\Sigma}_i), & i =1,\dotsc,n\,,
\end{aligned}
\end{equation*}
where $(\boldsymbol{\mu}_i)_{i=1}^n$ and $\left(\boldsymbol{\Sigma}_{i}\right)_{i=1}^n$ are sequences of random vectors and matrices, respectively. 
The latent parameters are assumed to be independently drawn from a random probability measure \citep{kingman1967completely}
\begin{equation*}
    (\boldsymbol{\mu}_1,\boldsymbol{\Sigma}_1),\dotsc,(\boldsymbol{\mu}_n,\boldsymbol{\Sigma}_n) \mid {F} \sim {F},
\end{equation*}
to which a Dirichlet process prior \citep{ferguson1973} is assigned
\begin{equation*}
    {F} \sim \text{DP}(\alpha, \text{G}).
\end{equation*}
Since ${F}$ is almost surely discrete, it induces a clustering of the coefficients, which we interpret as different styles of playing. Because the log-intensity surface over the grid is a linear transformation of the coefficients, distinct coefficient vectors necessarily yield distinct heatmaps. Moreover, the unconstrained covariance structure allows the Gaussian kernel to retain its clustering properties in the functional space as well.
The concentration parameter, $\alpha>0$, is assumed to be a realization from a $\text{Gamma}(\alpha_0,\beta_0)$ random variable, with shape $\alpha_0$ and rate $\beta_0$, while the baseline distribution, $\text{G}$, is a normal-inverse-Wishart distribution, which factorizes into a normal  distribution for $\boldsymbol{\mu}$ conditional on $\boldsymbol{\Sigma}$ and an inverse-Wishart distribution for $\boldsymbol{\Sigma}$
\begin{equation*}
    \text{G}(\text{d}\boldsymbol{\mu},\text{d}\boldsymbol{\Sigma}) = \text{N}_p\left(\text{d}\boldsymbol{\mu};\boldsymbol{\mu}_0,\frac{\boldsymbol{\Sigma}}{\lambda_0}\right) \times \text{Inv-Wishart}(\text{d}\boldsymbol{\Sigma};\nu_0,\boldsymbol{\Psi}_0).
\end{equation*}
The hyperparameters were chosen to guarantee an a priori diffuse behavior and, for the inverse-Wishart, uniform marginal priors on the correlations. In particular
\begin{equation} \label{eq:hyperpars}
    \alpha_0 = \beta_0 = \lambda_0 = 0.01, \quad \boldsymbol{\mu}_0 = \mathbf{0}_p, \quad \nu_0 = p + 1, \quad \boldsymbol{\Psi}_0 = \mathbf{I}_p.
\end{equation}

Related Bayesian nonparametric approaches for functional data include the work of \citet{scarpa2014enriched}, which adopts a Gaussian process baseline distribution. We instead opt for a spline basis representation to simplify computation and improve scalability. Our approach is similar in spirit to that of \citet{rigon2023enriched}; however, the variational approximation we propose can be recursively updated as new data become available.

\subsection{Variational approximation}
Due to the intractability of its normalizing constant, no closed-form solution is available for the posterior distribution. Furthermore, the high dimensionality of the problem and the label-switching issue that  characterizes mixture models make sampling-based inference computationally demanding \citep{celeux2000computational,marin2005bayesian}. Moreover, since we are considering data that arrive as a stream, Markov chain Monte Carlo methods would require a new run each time new data become available. Therefore, a mean field variational Bayes approximation \citep[MFVB,][]{ormerod2010explaining} of the posterior distribution is considered, following the approach of \citet{blei2006variational} for Dirichlet process mixtures.

We use $\pi$ and $q$ to denote both distributions and density functions associated with a common sample space of both observed and unobserved quantities.
We write the model in its stick-breaking representation \citep{sethuraman1994constructive} as an infinite mixture
\begin{equation*}
    \pi(\mathbf{b}_i \mid \boldsymbol{\mu}^*_1,\boldsymbol{\Sigma}^*_1,\pi_1,\boldsymbol{\mu}^*_2,\boldsymbol{\Sigma}^*_2,\pi_2,\dotsc) = \sum_{k=1}^\infty \pi_k \, \text{N}_p(\mathbf{b}_i; \boldsymbol{\mu}^*_k,\boldsymbol{\Sigma}^*_k),
\end{equation*}
where
\begin{equation*}
    \pi_k = V_k \prod_{h<k}(1-V_h) \quad,\,k = 1,2,\dotsc
\end{equation*}
\begin{align*}
 (\boldsymbol{\mu}^*_1,\boldsymbol{\Sigma}^{*}_1),(\boldsymbol{\mu}^*_2,\boldsymbol{\Sigma}^{*}_2),\dotsc &\overset{iid}{\sim} \text{G}(\boldsymbol{\mu}_0,\lambda_0,\nu_0,\boldsymbol{\Psi}_0) \\
 V_1,V_2,\dotsc &\overset{iid}{\sim} \text{Beta}(1,\alpha).
\end{align*}
Here, $V_{k+1}$ represents the fraction of the remaining probability mass that is assigned to the $(k+1)$-th mixture component after having distributed it to the previous $k$ components. The construction of the mixing weights $\{\pi_k\}_{k\geq1}$ is better understood by noting that, since they are constrained to sum to one, they can be thought of as portions of a unit length stick. First, the stick is broken at $V_1$ and the corresponding probability mass is assigned to $\pi_1$. Then, the remaining part of it is broken once more, this time at $V_2$ of its current length, which is $1-V_1$, assigning $V_2(1-V_1)$ probability mass to $\pi_2$. The procedure goes on forever, but the weights' distribution stochastically decreases as $k$ increases, concentrating closer and closer to zero a priori.

As is common in practice, we truncate the stick-breaking representation at a large number $T$ of mixture components, so that the resulting approximation error is negligible \citep{ishwaran2002approximate}. Having cast the model into a finite mixture, we let $Z_1,\dotsc,Z_n$ be a collection of random variables such that $Z_i = k$ if and only if $(\boldsymbol{\mu}_i,\boldsymbol{\Sigma}_i) = (\boldsymbol{\mu}_k^*,\boldsymbol{\Sigma}^{*}_k)$. This allows us to simplify the model specification as follows:
\begin{equation*}
    \mathbf{b}_i|z_i,\boldsymbol{\mu}^*_{z_i}, \boldsymbol{\Sigma}^{*}_{z_i} \sim \text{N}_p( \boldsymbol{\mu}^*_{z_i}, \boldsymbol{\Sigma}^{*}_{z_i}),\qquad i = 1,\dotsc,n. 
\end{equation*}

The posterior density, which we denote by
\begin{equation*}
    \pi(\mathbf{Z},\mathbf{V},\boldsymbol{\mu}^*,\boldsymbol{\Sigma}^*,\alpha \mid \mathbf{b}) = \frac{\pi(\mathbf{Z},\mathbf{V},\boldsymbol{\mu}^*,\boldsymbol{\Sigma}^*,\alpha,\mathbf{b})}{\pi(\mathbf{b})},
\end{equation*}
is then approximated using an almost fully factorized MFVB algorithm. In particular, denoting by $\boldsymbol{\theta} = (\mathbf Z,\mathbf V,\boldsymbol{\mu}^*,\boldsymbol{\Sigma}^*,\alpha)$ the vector of unknowns, $\pi(\boldsymbol \theta \mid \mathbf{b})$ is approximated within the family of variational densities that admit the following factorization
\begin{equation*}
  q(\mathbf{Z},\mathbf{V},\boldsymbol{\mu}^*,\boldsymbol{\Sigma}^*,\alpha) = q(\alpha)\prod_{i=1}^n q(Z_i)\prod_{k=1}^T q(V_k)\,q(\boldsymbol{\mu}^*_k,\boldsymbol{\Sigma}^*_k),
\end{equation*}
where the dependence between $\boldsymbol{\mu}^*_k$ and $\boldsymbol{\Sigma}^*_k$ is retained. Since the approximation truncates the number of mixture components to $T < \infty$, to guarantee that the stick-breaking representation holds, it is necessary to set
\begin{equation*}
    q(V_T) = \delta_{1}(V_T),
\end{equation*}
that is to say that all the remaining probability mass after the $(T-1)$-th break of the unit stick goes into the $T$-th group. Each variational density in the factorization is chosen to maximize the evidence lower bound (ELBO), defined as
\begin{equation}
\label{eq:ELBO}
    \text{ELBO} = \int q (\boldsymbol{\theta})\log\frac{\pi(\boldsymbol{\theta},\mathbf{b})}{q(\boldsymbol{\theta})}\text{d}\boldsymbol{\theta} = \mathbb{E}_q[\log\pi(\boldsymbol{\theta},\mathbf{b})] + H(q),
\end{equation}
where $\mathbb{E}_q[\cdot]$ denotes expectation with respect to the joint variational distribution $q$ and $H(q)$ is the entropy associated with it. As is well known in the literature \citep{ormerod2010explaining}, maximizing the ELBO is equivalent to minimizing the Kullback-Leibler divergence of the variational approximation from the posterior distribution $\pi(\boldsymbol{\theta} \mid \mathbf{b})$. 
We defer to the Supplementary Material the derivation of an iterative algorithm that converges to a local maximum of (\ref{eq:ELBO}).

\subsection{Streaming update of the posterior}
In modern football, new matches are played every week. For this reason, as in many other settings where data arrive sequentially, it is inconvenient to use a static model that must be rebuilt every time new data arrive; for practical purposes, one would like a tool that allows a simple update whenever information on new matches becomes available. One option to address this issue is to leverage the recursive updating property that characterizes the Bayesian framework, where it is always possible to incorporate previous results through the prior while obtaining a coherent final result. In particular, let $D_1,\dotsc,D_t$ be exchangeable batches of data (e.g., football matches played on different days or weeks), conditionally independent given the model parameters $\boldsymbol{\theta}$. The posterior density of $\boldsymbol{\theta}$ can be updated recursively as
\begin{equation*}
    \pi(\boldsymbol{\theta} \mid D_1,\dotsc,D_t) = \frac{\pi(D_t \mid \boldsymbol{\theta})\,\pi(\boldsymbol{\theta} \mid D_1,\dotsc,D_{t-1})}{\pi(D_t \mid D_1,\dotsc,D_{t-1})}.
\end{equation*}
Here the MFVB approach is used to approximate the posterior at each time step, in a similar manner to what is done in \citet{broderick2013streaming}. At time $t$, when the $t$-th batch arrives, the posterior density of $\boldsymbol{\theta}$ is approximated using as prior the variational approximation obtained at the previous step
\begin{equation*}
    \pi(\boldsymbol{\theta} \mid D_1,\dotsc,D_t) \propto \pi(D_t \mid \boldsymbol{\theta})\,\pi(\boldsymbol{\theta} \mid D_1,\dotsc,D_{t-1}) \approx \pi(D_t \mid \boldsymbol{\theta})\,q_{t-1}(\boldsymbol{\theta}) \approx q_t(\boldsymbol{\theta}).
\end{equation*}
Unlike the exact update, errors introduced at each step can accumulate over time. For our model, this procedure corresponds to using the variational distributions of $V_k$ and $(\boldsymbol{\mu}^*_k, \boldsymbol{\Sigma}^*_k)$, for each $k = 1,\dotsc,T$, obtained from the previous batch as priors for the new one. Components that are not occupied maintain variational distributions close to the original prior, allowing the creation of new clusters.

Since the Dirichlet process concentration parameter $\alpha$ controls the rate at which the number of clusters grows with the sample size \citep{antoniak1974}, we have chosen to learn it from the data as well through a hyperprior assignment. However, this was employed only for the first batch of data, given that in the following data the prior belief about the process concentration is already captured by the first batch approximated posterior. For this reason, a large $D_1$ was chosen in order to get a good estimate of data heterogeneity.

It is important to notice that the dimension of $\boldsymbol{\theta}$ increases with $t$. In particular, let $\bs{\theta}_t = (\bs{\eta},\bs{\xi}_t)$ denote the vector of parameters at time $t$. The $\bs{\eta}$ component represents the cluster parameters, its dimension is therefore constant through time, although many of its elements activate only when the corresponding mixture components are associated with a sufficient number of matches. The second component, $\bs{\xi}_t$, instead, changes with $t$ and represents the set of unit-specific unknowns, in this case the auxiliary variables ${\mathbf{Z}_t}$. While the updating of the $\bs{\eta}$ part, although approximated, is taken into account by the iterative approach, the updating of $\bs \xi_l$ for $l < t$ is not. Similar to Kalman filtering \citep{kalman1960new}, at each iteration an approximation of $\pi(\bs{\xi}_t|D_{1},\dotsc,D_{t})$ is obtained but when new data arrive the model provides no information about $\pi(\bs{\xi}_t|D_{1},\dotsc,D_{t+h})$ for any $h > 0$. Nonetheless, as a post-processing step that requires little additional time, one could always derive the variational approximation for any given $\bs{\xi}_t$ at time $t+h$ by simply using the corresponding variational densities of $\bs{\eta}$ obtained at time $t+h$. We defer such technical details to the Supplementary Material. 

From an applied perspective, this recursive procedure can help assess whether there have been changes in playing style in more recent times. Once the first batches of data have been collected and clustering has been performed on a substantial number of observations, the emergence of new clusters is expected to be rare, since under the Dirichlet process the probability of identifying a new cluster decreases when the number of observations grows. New clusters may still arise from matches with particularly anomalous heatmaps, which typically form very small groups, or from novel playing styles. At the team level, a team may adopt a specific playing style in a given season, only to undergo a change in style due, for example, to a change of coach that drastically modifies its approach to matches.

\section{Simulation study}
\label{sec:simulation}
To illustrate the behavior of our proposed method, we consider a simulated example. We generate $1000$ observations from a bivariate mixture of five Gaussian distributions, with different weights, means, and covariance matrices. We create five batches of size $200$, each containing observations from at most two of the original groups, and fit the model of Section \ref{sec:032} using our sequential MFVB algorithm, truncating the number of possible mixture components at $T=30$. In this way, we evaluate the ability of the method both to allocate new observations to existing clusters and to identify new clusters. Furthermore, to evaluate the accuracy of the approximation, we consider two comparisons. First, we use the single-batch MFVB algorithm, which considers the entire dataset at once. Then, we use MCMC to fit the same model, thereby avoiding the approximation errors arising from both the truncation and the variational approximation. We defer additional details about the simulation study to the Supplementary Material.

\begin{figure}[t!]
    \centering
    \includegraphics[width=0.45\textwidth]{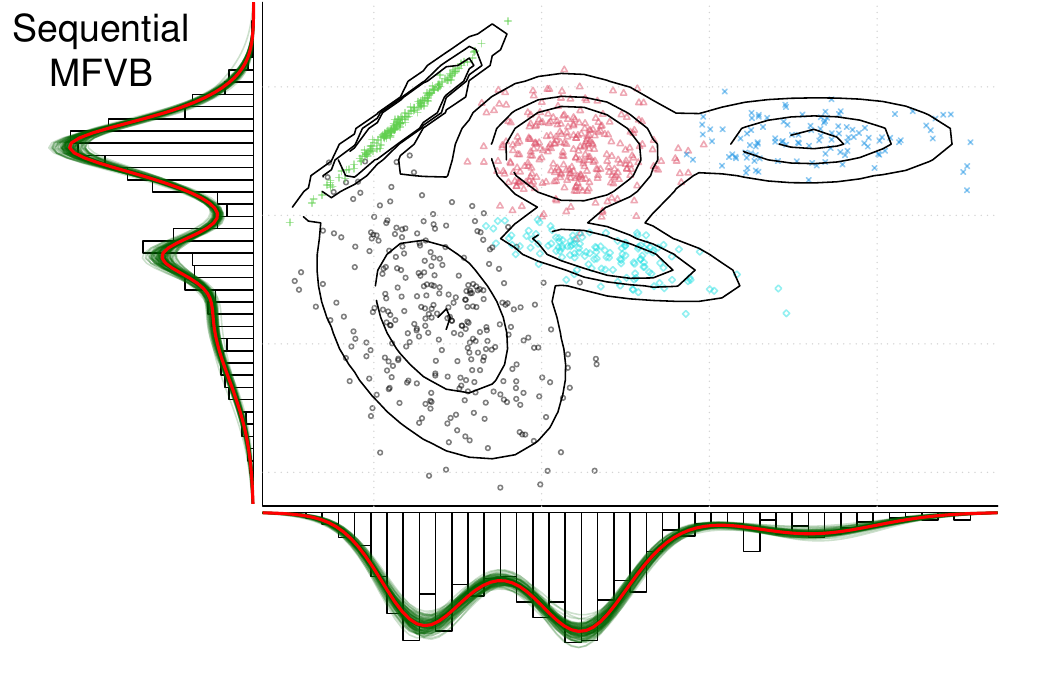}
    \includegraphics[width=0.45\textwidth]{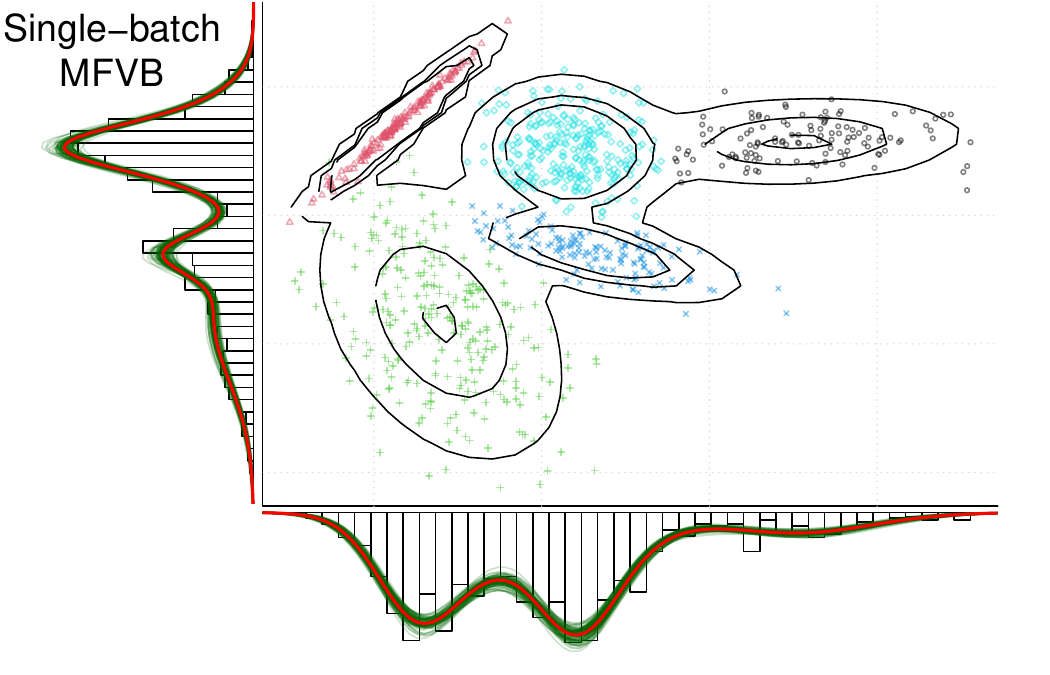}
    \includegraphics[width=0.45\textwidth]{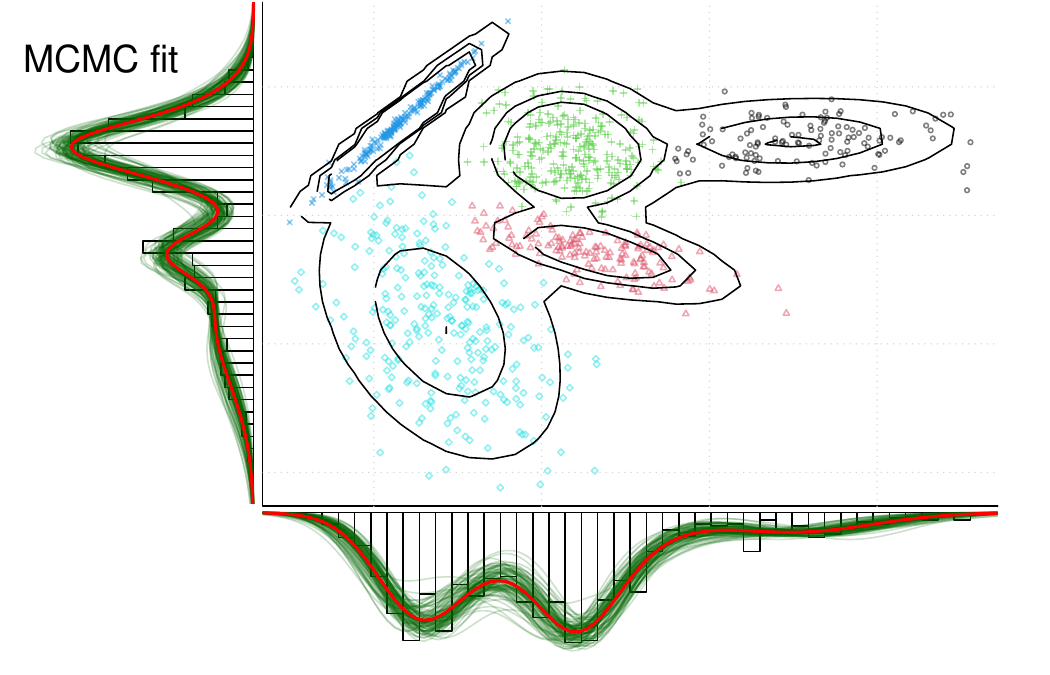}
    \caption{Model fit on simulated data using either MCMC or variational inference. Colors indicate the estimated clusters; red lines represent the expected marginal densities, green lines show $100$ draws from the inferred distribution, and contour lines depict the reconstructed bivariate density.}\label{fig:model_fit}
\end{figure}

Figure \ref{fig:model_fit} depicts the model fits obtained by the three methods. The histograms of the marginal distributions are overlaid with green lines representing draws of the nonparametric density function from either the posterior or its variational approximations. The red lines instead represent the expected density. While the point estimates of the three methods seem to agree, the uncertainty quantified by MCMC is clearly greater than that of both variational approximations, as the variation in the nonparametric marginal densities is larger. This is a well-known limitation of variational approximations \citep{giordano2015linear}, for which there is always a trade-off between scalability and accuracy.

Figure \ref{fig:model_fit} also shows the data scatter plot overlaid with expected bivariate density contours, with each point drawn in a different color according to its point estimate of cluster membership. The variational methods assign each observation to the cluster with the highest variational allocation probability, while the MCMC method, to avoid the difficulties arising from the label-switching phenomenon, constructs its point estimate by minimizing the \textit{variation of information} loss function \citep{meilua2007comparing}, which is invariant to label permutations.

All methods correctly identify the five mixture components, with highly accurate allocation of cluster memberships. The allocations vary only slightly across the three methods for some observations lying at the intersection of the different regions of attraction of the five mixture components.

\section{Clustering of football performances}
\label{sec:application}
In this section we discuss the results obtained by running our algorithm on the dataset described in Section~\ref{sec:data}. The data consisted of $6848$ multivariate statistical units (two per match), a small portion of which refers to historical matches played several decades ago. The observations were partitioned into $10$ batches and processed sequentially. The first batch contained $2000$ observations, while the remaining ones were partitioned into nine batches of approximately equal size. The order of the observations was randomized, to avoid temporal or team effects and to regard the batches as exchangeable, as assumed in Section~\ref{sec:model}. The evolution of playing styles over the years is investigated in a second phase, using the available information for each match.

\begin{figure}[t!]
    \centering
    \includegraphics[width=\textwidth]{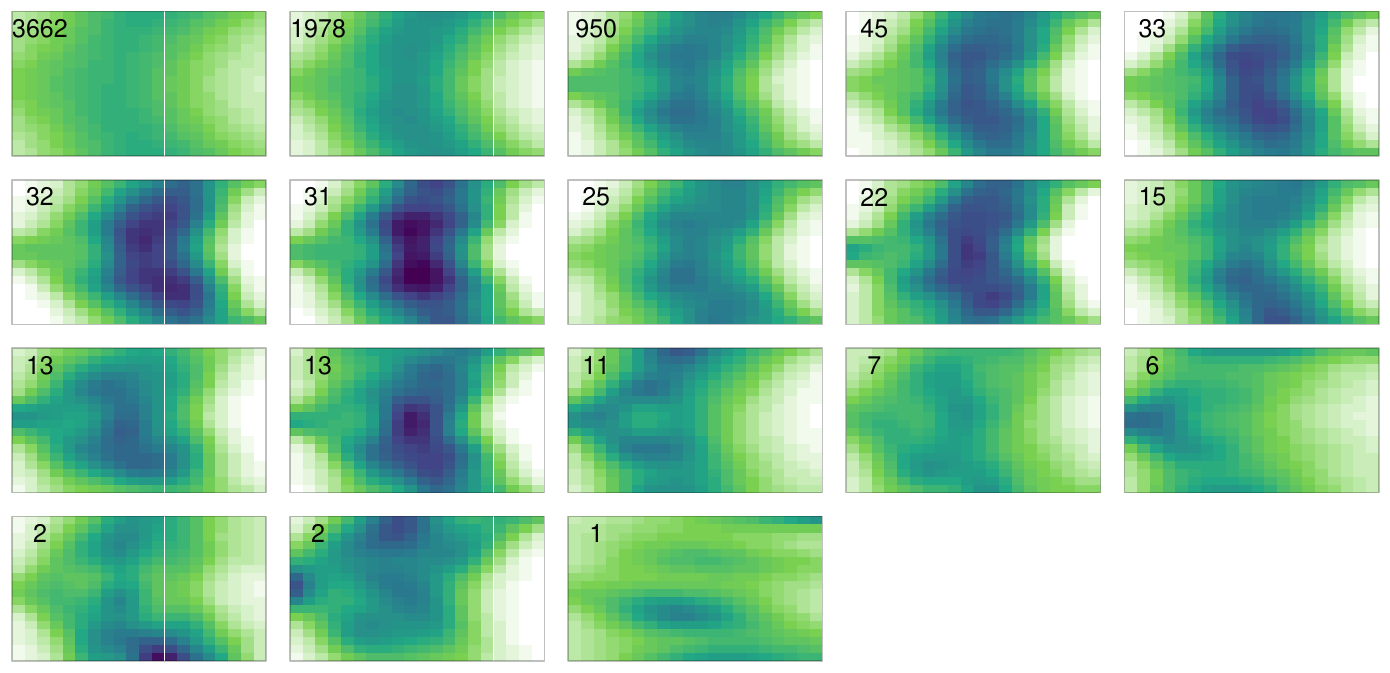}
    \caption{Mean bivariate functions regulating the number of passes in each cluster, in decreasing order of size (reported on the top left of each plot).}
    \label{fig:mean}
\end{figure}

The model adequately reconstructs the data distribution, at least as far as the marginal and bivariate distributions are concerned, as assessed by comparing fitted and empirical distributions of the coefficients. This is not surprising given that density estimation is one of the main goals of nonparametric models. In Figure~\ref{fig:mean} we show the different structures of the $18$ clusters detected.
The size of each group is reported on the top left of its plot; such a quantity was also used, in decreasing order, to relabel the clusters. As can be seen, the three largest ones identify the majority of the heatmaps. In particular, Table~\ref{tab:Table2} shows their exact proportion, highlighting how more than $95\%$ of the observations are assigned to these. 
\begin{table}[b!]
\centering
\caption{Percentage of observations in the five largest clusters.}
\label{tab:Table2}
\begin{tabular}{ccccc}
\toprule
Cluster 1 & Cluster 2 & Cluster 3 & Cluster 4 & Cluster 5 \\
\midrule
53.5 & 28.9 & 13.9 & 0.7 & 0.5 \\
\bottomrule
\end{tabular}
\end{table}
The subsequent ones contain few observations (between six and $48$ performances), while the last ones are clusters with some atypical matches, with only one or two observations. 

The analysis of the variational distributions across batches shows that they evolve coherently when new data arrive, yielding consistently distinct expected passing patterns on the field. New observations are either allocated to the most likely existing cluster, without substantially altering its characteristics, or to a new cluster, creating new active components of the model, which evolve coherently as well with the arrival of new data. This feature allows clusters to identify specific football behaviors,
whose interpretation is preserved as new data are processed.
\subsection{Interpretation of the clusters}
Looking at Figure \ref{fig:mean}, one can see which main characteristics are captured by the different mixture components. In the following, we describe these clusters qualitatively, naming them according to pass volume and the areas of the pitch where passes concentrate. In particular, the largest cluster presents the lowest pass volume, with a shaded ``C''-shaped heatmap, concentrated on the defensive side of the field. This playing style identifies defensive performances, in which teams prefer to play in their own half, with low ball possession. Such a tactical plan is likely associated with a high number of long balls and counter-attacks. This playing style can be expected in performances by weaker teams or, more generally, in matches played against a stronger opponent, which makes it difficult to take control of the game.

The second cluster presents an intermediate number of passes, and the ``C''-shape moves towards the offensive half of the field, indicating a more balanced approach to the match. Such an approach is typical of mid-table teams, which often employ a stabler tactical plan. However, strong or weak teams may also present a similar heatmap, mainly when they play against opponents of the same level. Clusters $3$ to $7$ and cluster $9$ show an accentuation of this shift to an even more offensive playing style, characterized by a larger number of passes that occur more in the opponent's half. Such playing styles are typical of dominant performances, where there is a large gap between the two teams' levels. Among them, cluster $7$ shows a dense network of passes in the midfield recalling \textit{tiki-taka}, while other clusters represent specific playing styles, such as cluster $13$, which avoids the central part of the pitch and concentrates play on the wings. The last clusters, with fewer than $12$ observations each, present atypical expected playing styles, with very few passes occurring either in the team's own penalty area or on the wings, without passing through the center of the field. The last cluster presents an even more peculiar behavior, with very few passes, occurring mainly on the right-hand side of the field.

To assess whether the playing styles captured by the clusters are meaningful, we looked at the distribution of cluster memberships for each team. In particular, in Table~\ref{tab:clusters} we report, for some teams, the proportions of observations allocated to the three largest clusters.
\begin{table}[t!]
\centering
\caption{Percentage of observations in the first three clusters, for all teams and for selected teams.}
\label{tab:clusters}
\begin{tabular}{lccc}
\toprule
Team & Cluster 1 & Cluster 2 & Cluster 3 \\
\midrule
All teams & 53.5 & 28.9 & 13.9 \\
Paris Saint-Germain & 1.1 & 29.5 & 51.6 \\
Barcelona & 6.0 & 32.1 & 44.3 \\
Tottenham Hotspur & 34.1 & 46.3 & 17.1 \\
OGC Nice & 28.6 & 50.0 & 19.0 \\
Sampdoria & 34.2 & 50.0 & 15.8 \\
Bristol City WFC & 87.5 & 12.5 & 0.0 \\
Getafe & 88.5 & 8.2 & 3.3 \\
Opponents of Arsenal & 73.7 & 14.5 & 7.9 \\
\bottomrule
\end{tabular}
\end{table}
The marginal distribution over all teams, reported in the first row, is never close to the team-specific ones. This result is coherent with the different levels and playing styles of the clubs. Paris Saint-Germain and Barcelona, for example, have won most of their domestic matches in recent years, tending to take control of possession. The model recognizes this feature, since only a small portion of their observations is allocated to the first cluster, the defensive one, while around half of their matches are associated with the third cluster, which represents a more offensive playing style. Several matches of these two teams are allocated to the following clusters, representing the most dominant and aggressive approaches to the match, even though they contain less than $4\%$ of all observations. This deviation from the overall proportions supports the initial intuition that teams exhibit heterogeneous behavior, reflecting differences in their competitive levels. 

To verify this characteristic also for teams that are not usually at the top of the standings, we consider mid-table teams from different leagues, such as Tottenham Hotspur, OGC Nice and Sampdoria. These clubs are usually in the middle of their tables, and their playing styles may vary depending on the opponent. The proportions from Table~\ref{tab:clusters} confirm these considerations: half of the observations of these teams are allocated to the second cluster, which we interpreted as an intermediate approach to the game, but a large part of their performances is allocated both to defensive clusters (around $30\%$ in the first cluster), which is likely to occur when playing against top clubs, and to offensive ones (around $15\%$ in the third cluster), presumably when playing against clubs in the relegation zone. Furthermore, clubs such as Getafe and Bristol City WFC often fight to avoid relegation, and their proportions in Table~\ref{tab:clusters} confirm a propensity for defensive approaches, since over $85\%$ of their observations are allocated to the first cluster, while very few performances are identified as offensive.

These considerations highlight the potential role of the opponent in the distribution of performances. This is confirmed, for example, by the last row of Table~\ref{tab:clusters}, which concerns matches played against Arsenal, a top club against which we would expect a defensive style to be common, since Arsenal tends to be dominant in most games it plays. Our model captures this feature, since almost $74\%$ of these observations are assigned to the defensive cluster, whereas the proportions assigned to the second and third clusters are lower than the marginal ones. The same feature was also observed when considering the opponents of other teams, both top-level clubs and teams fighting against relegation.

Another aspect of interest concerns the observations that our model associates with relatively small clusters. For example, our algorithm identifies only one singleton (cluster $18$), which contains one of the few matches recorded from Major League Soccer (MLS), the top men's professional league in the United States and Canada, whose playing style may differ from the European one. In this specific case, the heatmap is atypical, with a band-shaped distribution concentrated on the right wing. This anomalous behavior explains why the algorithm creates a new cluster to separate this specific performance from the other playing styles. Furthermore, this match was not included in the first batch of data, which shows the ability of the algorithm to create new clusters dynamically, recognizing when a new observation diverges from those already classified.

Clusters of intermediate size also yield interesting information. For instance, clusters $14$ and $15$ contain several matches from the FA Women’s Super League, suggesting a particular playing style in women’s matches. As another example, cluster $7$, which is associated with the possession-based style described above, similar to \textit{tiki-taka}, contains $31$ observations, many of which come from Barcelona or from national teams. Finally, cluster $10$, with $15$ observations, characterizes a particular playing style concentrated on the wings and includes matches from lower divisions.

\subsection{Post-processing analysis}
Another interesting aspect that our algorithm allows us to extract from the data, as a post-processing step, concerns the evolution of teams' playing styles over time. Some clubs may have been at the top of their leagues in some years, losing their status in more recent seasons. However, the dataset considered presents a sparse temporal structure for many teams. The only team observed consistently over many seasons is Barcelona, with a total of $526$ matches played from $2004$ onwards. For this reason, in Table~\ref{tab:barcelona}, we report, for each season between $2009$ and $2020$, the proportion of Barcelona's matches assigned to the intermediate cluster $2$, to the offensive cluster $3$, or to the other offensive clusters.
\begin{table}[t!]
\centering
\caption{Barcelona's cluster membership proportions for the intermediate cluster (Cl. 2), the main offensive cluster (Cl. 3) and the other offensive clusters, 4 to 7 and 9 (Off.), by season. Each season is indicated by its initial year.}
\label{tab:barcelona}
\setlength{\tabcolsep}{4pt}
\begin{tabular}{rrrrrrrrrrrrl}
\toprule
  & 2009 & 2010 & 2011 & 2012 & 2013 & 2014 & 2015 & 2016 & 2017 & 2018 & 2019 & 2020\\ 
\midrule
Cl. 2 & 0.40 & 0.48 & 0.49 & 0.34 & 0.29 & 0.49 & 0.21 & 0.15 & 0.31 & 0.26 & 0.09 & 0.06\\
Cl. 3 & 0.37 & 0.36 & 0.38 & 0.50 & 0.35 & 0.41 & 0.58 & 0.47 & 0.53 & 0.50 & 0.55 & 0.69\\
Off. & 0.14 & 0.09 & 0.14 & 0.16 & 0.29 & 0.10 & 0.16 & 0.21 & 0.11 & 0.12 & 0.30 & 0.17\\
\bottomrule
\end{tabular}
\end{table}
Our algorithm assigns an increasing proportion of Barcelona's matches to the third cluster over time, to the detriment of the second one. In particular, between $2009$ and $2014$, when Barcelona's playing style was mainly based on ball possession in the midfield, the offensive cluster $3$ has a proportion similar to that of the intermediate cluster $2$, whereas from $2015$ onwards the allocation to cluster $3$ is clearly larger. This reflects a change in Barcelona's playing style towards a more direct approach in recent years, with more passes on the wings and in the opponent's half, and with the proportion of matches assigned to cluster $3$ reaching its peak at $69\%$ in the $2020/2021$ season.

\begin{figure}[!t]
    \centering
    \includegraphics[width=\textwidth]{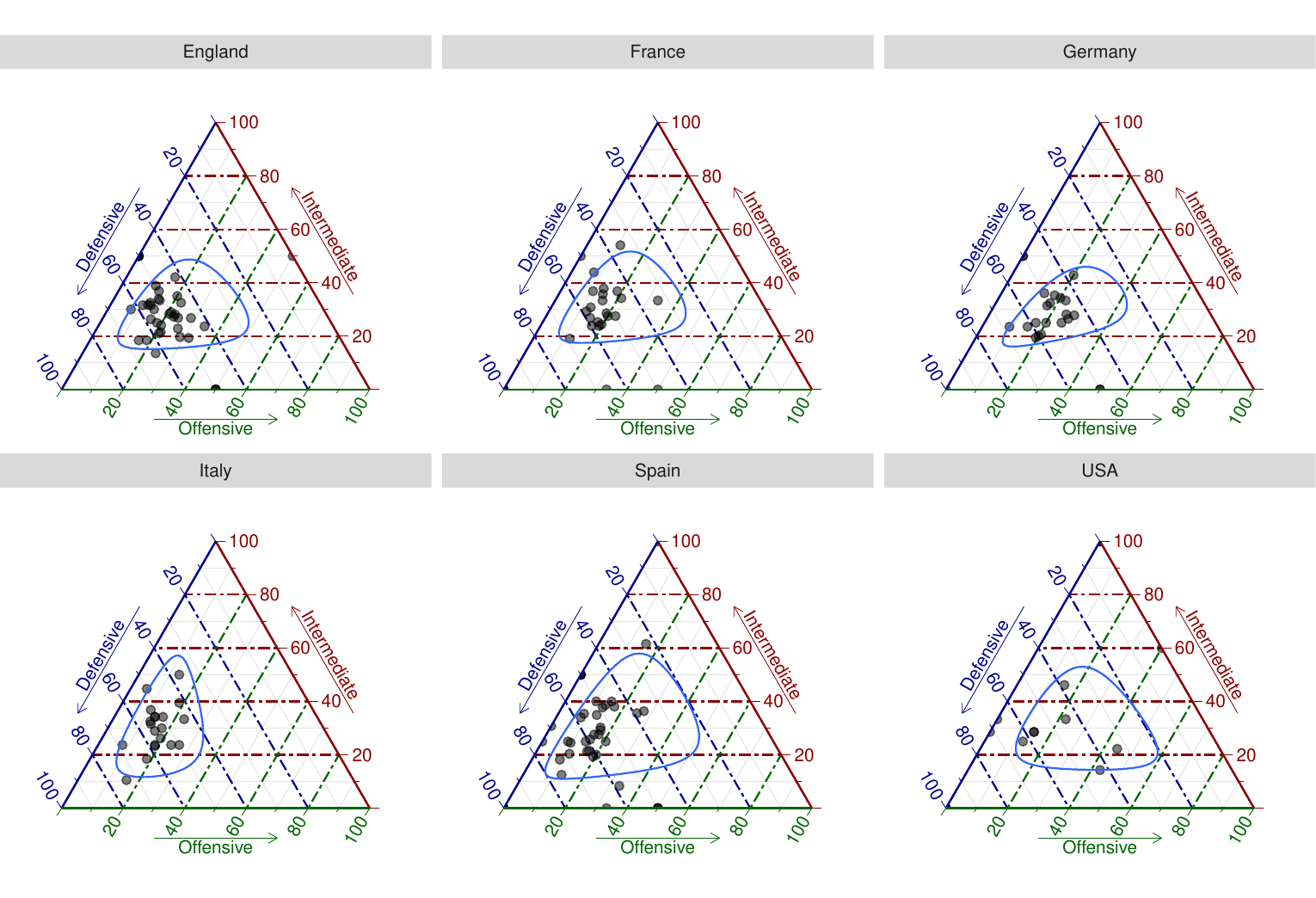}
    \caption{Distribution of clubs across the three playing-style classes (defensive, intermediate, offensive), by nation.}
    \label{fig:simplexes}
\end{figure}

The cluster-induced representation of playing styles was paired with information about the teams' nationality to assess whether there are differences in their way of approaching the game. To do so, we consider three classes of playing style: defensive, given by cluster $1$, intermediate, given by cluster $2$, and offensive, given by clusters $3$ to $7$. The remaining clusters, which are small and characterized by atypical behaviors, are excluded from this analysis. For teams from the most frequent nations in the dataset, namely Italy, Spain, Germany, France, England and the United States, we compute the proportions of observations in these three classes, normalized so that they sum to one. The result is, for each team, a vector of coordinates in the two-dimensional simplex
\begin{equation*}
    \Delta_2 = \{ (x_1,x_2,x_3) \in [0,1]^3 : x_1 + x_2 + x_3 = 1\},
\end{equation*}
whose coordinates represent the team's propensity to adopt the corresponding playing style. In Figure~\ref{fig:simplexes}, such vectors are depicted for each nation in a two-dimensional representation of the simplex, namely a triangle (ternary plot) in which each axis corresponds to one of the three playing-style classes and each point indicates a club.
To facilitate the graphical interpretation of the main differences, we have also added contours corresponding to the $95\%$ level, based on the Mahalanobis distance computed in the isometric log-ratio transformed coordinate space \citep{hartmann2023geo}. France and England show a similar pattern. Spain is also quite similar, with a stronger concentration of clubs with a low proportion of offensive matches. Germany and Italy appear different from these nations, since the former presents less variability in the offensive class, while the latter shows a strong heterogeneity in the intermediate class. For the United States we have a smaller number of observations, which leads to a sparser distribution, with some teams showing a propensity to approach the match with an offensive style.

\section{Discussion}
\label{sec:discussion}
With the present work, we have modeled the playing style of matches played by different teams in various seasons through an infinite mixture model, inducing a soft clustering of the data, automatically selecting the number of clusters and allowing it to grow as new data arrive. Inference was carried out via a sequential variational approximation of the posterior distribution, which avoids refitting the model as new data arrive and updates the features of the previous mixture components, each representing a playing style. The resulting algorithm is fast, allowing new matchdays to be classified as either consistent with previous playing styles or anomalous. The same procedure can also be applied to other spatial count data that are observed over a fixed domain and arrive sequentially.

Our analysis confirmed what was hypothesized in the first sections, namely that football matches can be grouped into a small number of clusters that collect almost all the observations. Such clusters represent different playing styles that can be summarized as defensive, intermediate, and offensive. The data show a strong connection between these clusters and the level of the teams and of their opponents, as well as their characteristics. Furthermore, the analysis of less frequent clusters revealed other recurring patterns that are coherent with the behavior of specific teams, or that suggest some similarity between them. For example, women's matches tend to be allocated to specific clusters and this could be related to a difference in playing style between men's and women's matches.

A feature not considered in this work was the dependence between the playing styles of two teams facing each other. A possible approach to account for it is to jointly model the coefficients of both teams in each match with a Gaussian kernel with unstructured covariance. We leave to future work ways to account for this dependence; another approach would be to impose a specific covariance structure that keeps the parameter space manageable, allowing for the direct modeling of the dependence without losing the scalability of the updating procedure.

Another aspect not considered here is the inclusion of other descriptive features in the modeling phase, such as the ranking of the teams or the final results of the match, which are expected to influence the course of the game. This could be useful, for example, to discover differences between matches of teams of the same level, distinguishing balanced matches, with a similar number of passes for both clubs, from unbalanced ones. Moreover, the dataset is heterogeneous and is not a random sample of the matches, and this has consequences for the relative frequencies of the clusters. It includes different leagues, seasons, genders and competitive levels. However, this information is considered only in the post-processing step and these analyses do not allow us to disentangle the effects of these factors on the playing style.

From a methodological point of view, updating the variational approximation one batch at a time is not equivalent to a single fit of the model on all the data. In this way, errors may accumulate over time. Moreover, the order of the matches was randomized to preserve exchangeability. It would be interesting to relax this assumption. A final potential extension concerns the smoothing phase, which we treated as a pre-processing step and did not include in the model. In particular, the degree of smoothing is selected separately for each observation, so that the coefficients of different matches are estimated with different penalties, which may partly affect the clustering. A fully generative model would propagate the uncertainty of the smoothing step to the clustering and would allow cluster-specific smoothing that could reveal further interesting features.

\section*{Acknowledgements}
The authors acknowledge the opportunity to present and discuss a preliminary version of this work during the PhD course \textit{Statistical Models} at the University of Padova.

\bibliography{bibliography}

\appendix
\renewcommand{\thesection}{S\arabic{section}}
\renewcommand{\thefigure}{S\arabic{figure}}
\renewcommand{\thetable}{S\arabic{table}}
\renewcommand{\theequation}{S\arabic{equation}}
\renewcommand{\theHfigure}{S\arabic{figure}}
\renewcommand{\theHtable}{S\arabic{table}}
\renewcommand{\theHequation}{S\arabic{equation}}
\setcounter{figure}{0}
\setcounter{table}{0}
\setcounter{equation}{0}

\clearpage
\begin{center}
{\Large\bfseries Supplementary Material}
\end{center}

\section{Inferential procedure}

\subsection*{Model density}
The posterior density of the model defined in the main paper reads
\begin{equation*}
 \begin{aligned}
 \pi(\mathbf{Z},\mathbf{V},\boldsymbol{\mu}^*,\boldsymbol{\Sigma}^*,\alpha \mid \mathbf{b}) &\propto \frac{\beta_0^{\alpha_0}}{\Gamma(\alpha_0)} \alpha^{\alpha_0 - 1} e^{-\beta_0 \alpha} \\
 & \quad \prod_{k=1}^{\infty} \bigg(\frac{1}{(2\pi)^{p/2}|\boldsymbol{\Sigma}_k^*|^{1/2}}\bigg)^{\sum_{i=1}^n \mathcal{I}(Z_i = k)} \\
 & \quad\qquad \exp \bigg\{ -\frac{1}{2}\sum_{i=1}^{n}\mathcal{I}(Z_i = k)(\mathbf{b}_i-\boldsymbol{\mu}_k^*)^\top\boldsymbol{\Sigma}_{k}^{*-1}(\mathbf{b}_i-\boldsymbol{\mu}_k^{*}) \bigg\} \\
 & \quad\qquad (2\pi)^{-p/2}\lambda_0^{p/2}|\boldsymbol{\Sigma}_k^*|^{-1/2}\exp\Big\{- \frac{\lambda_0}{2}(\boldsymbol{\mu}_k^*-\boldsymbol{\mu}_0)^\top\boldsymbol{\Sigma}_k^{*-1}(\boldsymbol{\mu}_k^*-\boldsymbol{\mu}_0) \Big\}\\
 & \quad \qquad \frac{|\boldsymbol{\Psi}_0|^{\nu_0/2}}{2^{\nu_0p/2} \Gamma_p(\nu_0/2)}|\boldsymbol{\Sigma}_k^*|^{-(\nu_0+p+1)/2}\exp\Big\{ -\frac{1}{2}\text{tr}(\boldsymbol{\Psi}_0\boldsymbol{\Sigma}_k^{*-1}) \Big\} \\
 & \quad\qquad V_k^{\sum_{i=1}^n \mathcal{I}(Z_i = k)} (1-V_k)^{\sum_{i=1}^n \mathcal{I}(Z_i > k)} \\
 & \quad\qquad \frac{\Gamma(\alpha+1)}{\Gamma(\alpha)} (1-V_k)^{\alpha-1}.
 \end{aligned}
\end{equation*}

\subsection*{Variational approximation}
The variational problem searches for the probability distribution $q$ that minimizes the Kullback-Leibler divergence with respect to the true posterior
\[
\mathrm{KL}\left(q \,\|\, \pi(\boldsymbol{\theta}\mid\mathbf{b})\right)
=
\int q(\boldsymbol{\theta})
\log\left(
\frac{q(\boldsymbol{\theta})}
{\pi(\boldsymbol{\theta}\mid\mathbf{b})}
\right)
\,\mathrm{d}\boldsymbol{\theta}.
\]
This is equivalent to maximizing the evidence lower bound (ELBO), which is defined as $\int q(\bs \theta)\allowbreak\log\{\pi(\bs \theta,\mathbf{b})/ q(\bs \theta)\}\, \text{d}\bs \theta$. When an MFVB approach is employed, the choice of the functional form of the $q$-s arises naturally because, when optimized with respect to $q_h(\theta_h)$, the ELBO can always be rewritten as
\begin{equation*}
\text{ELBO}(\theta_h;\bs \theta_{-h},\mathbf{b}) = \int q_h(\theta_h)\,\mathbb{E}_{\bs \theta_{-h}}[ \log\pi(\bs \theta,\mathbf{b}) ]\, \text{d}\theta_h + H(q_h(\theta_h)) + \text{const},
\end{equation*}
where const indicates all the additive terms that depend neither on $\theta_h$ nor on $q_h$ and $H(q_h)$ denotes the entropy of $q_h$.
The term $\mathbb{E}_{\bs \theta_{-h}}[ \log\pi(\bs \theta,\mathbf{b}) ]$ can be seen as the logarithm of another joint density that depends only on $\theta_h$ and $\mathbf{b}$:
\begin{equation*}
\tilde\pi(\theta_h,\mathbf{b}) = \frac{\exp\{ \mathbb{E}_{\bs \theta_{-h}}[\log\pi(\bs \theta,\mathbf{b})] \}}{\int \exp\{ \mathbb{E}_{\bs\theta_{-h}}[\log\pi(\bs \theta,\mathbf{b})] \}\, \text{d}\theta_h\, \text{d}\mathbf{b}},
\end{equation*}
so the ELBO, as a function only of $q_h(\theta_h)$, can be rewritten as
\begin{equation*}
\text{ELBO}(\theta_h;\bs \theta_{-h},\mathbf{b}) = \int q_h(\theta_h)\log\frac{\tilde\pi(\theta_h,\mathbf{b})}{q_h(\theta_h)}\,\text{d}\theta_h + \text{const}.
\end{equation*}
Clearly, taking
\begin{equation*}
\begin{aligned}
q_h(\theta_h) &= \tilde\pi(\theta_h \mid \mathbf{b})\\ 
&= \frac{\tilde\pi(\theta_h,\mathbf{b})}{\tilde\pi(\mathbf{b})}\\
& = \frac{ \exp\{ \mathbb{E}_{\bs \theta_{-h}}[\log\pi(\bs \theta,\mathbf{b})] \} }{ \int \exp\{ \mathbb{E}_{\bs \theta_{-h}}[\log\pi(\bs \theta,\mathbf{b})] \}\, \text{d}\theta_h } 
\end{aligned}
\end{equation*}
makes the localized ELBO reach its maximum
\begin{equation*}
\begin{aligned}
\text{ELBO}(\theta_h;\bs \theta_{-h},\mathbf{b}) &= \int \tilde\pi(\theta_h \mid \mathbf{b})
\log\frac{\cancel{\tilde\pi(\theta_h,\mathbf{b})}\,\tilde\pi(\mathbf{b})}{\cancel{\tilde\pi(\theta_h,\mathbf{b})}}\,\text{d}\theta_h \\
&= \log\tilde\pi(\mathbf{b})\int\tilde\pi(\theta_h \mid \mathbf{b})\,\text{d}\theta_h \\
&= \log\tilde\pi(\mathbf{b}),
\end{aligned}
\end{equation*}
which is the maximum, since for any $q_h$ the localized ELBO equals $\log\tilde\pi(\mathbf{b}) - \text{KL}\big(q_h \,\|\, \tilde\pi(\theta_h \mid \mathbf{b})\big)$ and the Kullback-Leibler divergence is non-negative. Therefore, it also maximizes the original ELBO with respect to $q_h(\theta_h)$. This is true for all the $h$-indexed variational densities induced by the factorization. The only problem is that the shape of $q_h$ depends on the expected values with respect to the other variational densities. These quantities are still unknown, but an iterative algorithm that updates each $q_h$ using the most recent values of the other variational distributions can be employed. Convergence of the algorithm can be assessed by monitoring the convergence of the global ELBO to a local maximum, which for the model presented in the main paper reads, up to additive constants,
\begin{align*}
\text{ELBO} &= (\alpha_0 - 1)\mathbb{E}_{q(\alpha)}[\log\alpha] - 
        \beta_0\mathbb{E}_{q(\alpha)}[\alpha] + \\
     & \qquad \sum_{k=1}^T -\frac{1}{2}\left[ \lambda_0 
       \mathbb{E}_{q(\boldsymbol{\mu}_k^*, \boldsymbol{\Sigma}_k^*)}
       \left[
       (\boldsymbol{\mu}_k^* - \boldsymbol{\mu}_0)^\top \boldsymbol{\Sigma}_k^{*-1} (\boldsymbol{\mu}_k^* - \boldsymbol{\mu}_0)
       \right]\right]+\\
     &\qquad \qquad -\frac{1}{2}\Big[
       \sum_{i=1}^n\mathbb{E}_{q(Z_i)}[\mathcal{I}(Z_i = k)] \\
     &\qquad \qquad \qquad \mathbb{E}_{q(\boldsymbol{\mu}_k^*, \boldsymbol{\Sigma}_k^*)}
       \big[
       (\mathbf{b}_i - \boldsymbol{\mu}_k^*)^\top \boldsymbol{\Sigma}_k^{*-1} (\mathbf{b}_i - \boldsymbol{\mu}_k^*) + \log|\boldsymbol{\Sigma}_k^*|
       \big]\Big] - \\
     & \qquad\qquad \frac{1}{2}\left(\nu_0 + p + 2 \right)
       \mathbb{E}_{q(\boldsymbol{\Sigma}_k^*)}[\log|\boldsymbol{\Sigma}_k^*|] - \frac{1}{2}
       \mathbb{E}_{q(\boldsymbol{\Sigma}_k^*)}[\text{tr}(\boldsymbol{\Psi}_0 \boldsymbol{\Sigma}_k^{*-1})] + \\ 
     & \qquad \sum_{k=1}^{T-1} \mathbb{E}_{q(\alpha)}[\log\alpha] + 
       \mathbb{E}_{q(\alpha)}[\alpha-1]\,\mathbb{E}_{q(V_k)}[\log(1-V_k)] + \\
     & \qquad\qquad \sum_{i=1}^n \mathbb{E}_{q(Z_i)}[\mathcal{I}(Z_i = k)]\, 
       \mathbb{E}_{q(V_k)}[\log V_k] \\
     & \qquad\qquad\qquad + \mathbb{E}_{q(Z_i)}[\mathcal{I}(Z_i > k)]\, \mathbb{E}_{q(V_k)}[\log(1-V_k)] + \\
     & \qquad \sum_{i=1}^n H(q(Z_i)) + \sum_{k = 1}^{T-1} H(q(V_k)) + \sum_{k=1}^T H(q(\boldsymbol{\mu}_k^*,\boldsymbol{\Sigma}^{*}_k)) + H(q(\alpha)).
\end{align*}

\subsection*{Variational distribution derivation for the first batch of data}
Here we present the derivation of each variational distribution. With an abuse of notation, $q$ will indicate both the variational distribution and density for a model's parameter.
\begin{itemize}

\item For $k = 1,\dotsc,T$ the variational density for the mean and covariance parameters of the $k$-th component of the mixture reads

\small
\begin{align*}
q(\boldsymbol{\mu}_k^*,\boldsymbol{\Sigma}^{*}_k) 
&\propto \exp\Bigg\{ 
\mathbb{E}_{-\boldsymbol{\mu}_k^*,\boldsymbol{\Sigma}^{*}_k}
\Big[
-\frac{\nu_0 + p + 1}{2} \log|\boldsymbol{\Sigma}_k^*|
-\frac{1}{2}\text{tr}(\boldsymbol{\Psi}_0\boldsymbol{\Sigma}_{k}^{*-1})  \\
&\qquad\qquad\qquad\qquad\qquad
-\frac{1}{2}\log|\boldsymbol{\Sigma}_k^*|
-\frac{\lambda_0}{2}(\boldsymbol{\mu}_k^*-\boldsymbol{\mu}_0)^\top
\boldsymbol{\Sigma}_k^{*-1}
(\boldsymbol{\mu}_k^*-\boldsymbol{\mu}_0)
\Big]
\Bigg\}  \\
&\quad \times
\exp\Bigg\{
\mathbb{E}_{-\boldsymbol{\mu}_k^*,\boldsymbol{\Sigma}^{*}_k}
\Big[
-\frac{\sum_{i=1}^n \mathcal{I}(Z_i = k)}{2}\log|\boldsymbol{\Sigma}^{*}_k|  \\
&\qquad\qquad\qquad\qquad\qquad
-\frac{1}{2}\sum_{i=1}^n\mathcal{I}(Z_i = k)
(\mathbf{b}_i-\boldsymbol{\mu}_k^*)^\top
\boldsymbol{\Sigma}_k^{*-1}
(\mathbf{b}_i-\boldsymbol{\mu}_k^*)
\Big]
\Bigg\} \\
&=
\exp\Bigg\{
-\left(
\frac{\sum_{i=1}^n\mathbb{P}(Z_i = k) + \nu_0 + p + 2}{2}
\right)
\log|\boldsymbol{\Sigma}^{*}_k|
\Bigg\} \\
&\quad \times
\exp\Bigg\{
-\frac{1}{2}\text{tr}\Bigg[
\boldsymbol{\Psi}_0
+ \sum_{i=1}^n \mathbb{P}(Z_i = k)
(\mathbf{b}_i-\tilde{\mathbf{y}}_k
+ \tilde{\mathbf{y}}_k-\boldsymbol{\mu}_k^*) \\
&\qquad\qquad\qquad\qquad\qquad
(\mathbf{b}_i-\tilde{\mathbf{y}}_k
+ \tilde{\mathbf{y}}_k-\boldsymbol{\mu}_k^*)^\top \\
&\qquad\qquad\qquad\qquad\qquad
+ \lambda_0
(\boldsymbol{\mu}_k^*-\boldsymbol{\mu}_0)
(\boldsymbol{\mu}_k^*-\boldsymbol{\mu}_0)^\top
\Bigg]
\boldsymbol{\Sigma}_k^{*-1}
\Bigg\}
\end{align*}
\normalsize

where $\tilde{\mathbf{y}}_k = \frac{\sum_{i=1}^n \mathbb{P}(Z_i = k) \mathbf{b}_i }{\sum_{i=1}^n\mathbb{P}(Z_i = k)}$. 
Using a decomposition similar to the scalar case and leveraging the following property
\small
\begin{align*}
&\sum_{i=1}^n \mathbb{P}(Z_i = k) (\boldsymbol{\mu}_k^* - \tilde{\mathbf{y}}_k)(\boldsymbol{\mu}_k^* - \tilde{\mathbf{y}}_k)^\top + \lambda_0(\boldsymbol{\mu}_k^* - \boldsymbol{\mu}_0)(\boldsymbol{\mu}_k^* - \boldsymbol{\mu}_0)^\top = \\
& \qquad \qquad
\left(\sum_{i=1}^n \mathbb{P}(Z_i = k) + \lambda_0\right)\left(\boldsymbol{\mu}_k^* - \frac{\sum_{i=1}^n \mathbb{P}(Z_i = k)\tilde{\mathbf{y}}_k + \lambda_0\boldsymbol{\mu}_0}{\sum_{i=1}^n \mathbb{P}(Z_i = k) + \lambda_0}\right) \\
& \qquad \qquad \qquad
\left(\boldsymbol{\mu}_k^* - \frac{\sum_{i=1}^n \mathbb{P}(Z_i = k)\tilde{\mathbf{y}}_k + \lambda_0\boldsymbol{\mu}_0}{\sum_{i=1}^n \mathbb{P}(Z_i = k) + \lambda_0}\right)^\top \\
& \qquad \qquad + \frac{ \sum_{i=1}^n \mathbb{P}(Z_i = k) \lambda_0 }{\sum_{i=1}^n \mathbb{P}(Z_i = k) + \lambda_0}(\tilde{\mathbf{y}}_k - \boldsymbol{\mu}_0)(\tilde{\mathbf{y}}_k - \boldsymbol{\mu}_0)^\top\,,
\end{align*}
\normalsize
a final form is obtained as
\begin{equation*}
\begin{aligned}
q(\boldsymbol{\mu}_k^*,\boldsymbol{\Sigma}^{*}_k) 
= \text{G}\Bigg(
&\underbrace{
\frac{\sum_{i=1}^n \mathbb{P}(Z_i = k)\mathbf{b}_i + \lambda_0\boldsymbol{\mu}_0}
{\sum_{i=1}^n \mathbb{P}(Z_i = k) + \lambda_0}
}_{\tilde{\boldsymbol{\mu}}_k}, \quad\underbrace{
\lambda_0 + \sum_{i=1}^n\mathbb{P}(Z_i = k)
}_{\tilde\lambda_k}, \\[6pt]
&\underbrace{
\nu_0 + \sum_{i=1}^n\mathbb{P}(Z_i = k)
}_{\tilde \nu_k}, \\[6pt]
&\underbrace{
\boldsymbol{\Psi}_0 + \mathbf{S}_k +
\frac{\sum_{i=1}^n \mathbb{P}(Z_i = k)\lambda_0}
{\sum_{i=1}^n \mathbb{P}(Z_i = k) + \lambda_0}
(\tilde{\mathbf{y}}_k - \boldsymbol{\mu}_0)
(\tilde{\mathbf{y}}_k - \boldsymbol{\mu}_0)^\top
}_{\tilde{\boldsymbol{\Psi}}_k}
\Bigg)
\end{aligned}
\end{equation*}
where
\begin{equation*}
\mathbf{S}_k = \sum_{i=1}^n \mathbb{P}(Z_i = k)(\mathbf{b}_i - \tilde{\mathbf{y}}_k)(\mathbf{b}_i - \tilde{\mathbf{y}}_k)^\top.
\end{equation*}

\item For $k = 1,\dotsc,T-1$, the optimal density for the probability sticks of the stick-breaking representation reads
\small
\begin{equation*}
q(V_k) \propto \exp\left\{ \mathbb{E}_{-V_k}\left[ \sum_{i=1}^n \mathcal{I}(Z_i = k) \log V_k + 
\left(\alpha + \sum_{i=1}^n \mathcal{I}(Z_i > k) - 1 \right)\log(1-V_k) \right] \right\}.
\end{equation*}
\normalsize
Therefore, the corresponding variational distributions are
\small
\begin{equation*}
q(V_k) \sim \text{Beta}\left(\, \underbrace{1 + \sum_{i=1}^n \mathbb{P}(Z_i = k) }_{\tilde\alpha_k} \,,\, 
\underbrace{\mathbb{E}_{q(\alpha)}[\alpha] + \sum_{i=1}^n \mathbb{P}(Z_i > k) }_{\tilde\beta_k} \,\right).
\end{equation*}
\normalsize

\item For $i = 1,\dotsc, n$
\small
\begin{equation*}
\begin{aligned}
\mathbb{P}(Z_i = k) \propto \exp\Bigg\{ \mathbb{E}_{-Z_i}\Bigg[ & -\frac{1}{2}\left[ \log|\boldsymbol{\Sigma}^{*}_k| + (\mathbf{b}_i-\boldsymbol{\mu}_k^*)^\top\boldsymbol{\Sigma}_k^{*-1}(\mathbf{b}_i-\boldsymbol{\mu}_k^*)\right] \\
& + \log V_k + \sum_{h<k}\log(1-V_h) \Bigg] \Bigg\}
\end{aligned}
\end{equation*}
\normalsize
\footnotesize
\begin{equation*}
\begin{aligned}
q(Z_i = k)
= \tilde{\pi}_{ik}
= \frac{
\exp\left\{
\begin{aligned}
&-\frac{1}{2}\,
\mathbb{E}_{q(\boldsymbol{\mu}_k^*,\boldsymbol{\Sigma}^{*}_k)}
\Big[
\log|\boldsymbol{\Sigma}^{*}_k|
+ (\mathbf{b}_i-\boldsymbol{\mu}_k^*)^\top
\boldsymbol{\Sigma}_k^{*-1}
(\mathbf{b}_i-\boldsymbol{\mu}_k^*)
\Big] \\
&+ \mathbb{E}_{q(V_k)}[\log V_k]
+ \sum_{h<k}\mathbb{E}_{q(V_h)}[\log(1-V_h)]
\end{aligned}
\right\}
}{
\sum_{k'=1}^T
\exp\left\{
\begin{aligned}
&-\frac{1}{2}\,
\mathbb{E}_{q(\boldsymbol{\mu}_{k'}^*,\boldsymbol{\Sigma}^{*}_{k'})}
\Big[
\log|\boldsymbol{\Sigma}^{*}_{k'}|
+ (\mathbf{b}_i-\boldsymbol{\mu}_{k'}^*)^\top
\boldsymbol{\Sigma}_{k'}^{*-1}
(\mathbf{b}_i-\boldsymbol{\mu}_{k'}^*)
\Big] \\
&+ \mathbb{E}_{q(V_{k'})}[\log V_{k'}]
+ \sum_{h<k'}\mathbb{E}_{q(V_h)}[\log(1-V_h)]
\end{aligned}
\right\}
}.
\end{aligned}
\end{equation*}
\normalsize

\item For the concentration parameter $\alpha$, the optimal density is given by
\begin{equation*}
q(\alpha) \propto \exp\left\{ \mathbb{E}_{-\alpha}\left[ (\alpha_0 + T - 2)\log\alpha - \alpha\left[\beta_0 - \sum_{k=1}^{T-1}\log(1-V_k)\right] \right] \right\}.
\end{equation*}
Therefore, the corresponding variational distribution reads
\begin{equation*}
q(\alpha) \sim \text{Gamma}\left(\, \underbrace{\alpha_0 + T - 1}_{\tilde\alpha_0} \,,\,
\underbrace{\beta_0 - \sum_{k=1}^{T-1}\mathbb{E}_{q(V_k)}[\log(1-V_k)]}_{\tilde\beta_0}\,\right).
\end{equation*}

\end{itemize}

The parameters $\{(\tilde{\boldsymbol{\mu}}_k,\tilde\lambda_k,\tilde \nu_k,\tilde{\boldsymbol{\Psi}}_k)\}_{k=1}^T$,
$\{(\tilde\alpha_k,\tilde\beta_k)\}_{k=1}^{T-1}$, 
$\{\tilde\pi_{ik}\}_{i = 1,\dotsc,n \,,k = 1,\dotsc,T}$, $\tilde\alpha_0$ and
$\tilde\beta_0$ are called variational parameters. In order to derive their closed-form expressions, it is useful to state some analytic results. Most of them can be found in \citet{gupta2010parametric}.

\begin{itemize}
\item If $\mathbf{X} \sim \text{N}_p(\boldsymbol{\mu},\boldsymbol{\Sigma})$, then 
\begin{equation*}
\mathbb{E}[(\mathbf{X} - \mathbf{a})^\top(\mathbf{X}-\mathbf{a})] = (\boldsymbol{\mu} - \mathbf{a})^\top(\boldsymbol{\mu}-\mathbf{a}) + \text{tr}(\boldsymbol{\Sigma})
\end{equation*}

\item If $X \sim \text{Beta}(a,b)$, then
\begin{align*}
\mathbb{E}[\log X] &= \psi(a) - \psi(a+b) \\
\mathbb{E}[\log(1-X)] &= \psi(b) - \psi(a+b) 
\end{align*}

\item If $X \sim \text{Gamma}(a,b)$, then
\begin{align*}
\mathbb{E}[X] &= \frac{a}{b} \\
\mathbb{E}[\log(X)] &= \psi(a) - \log(b)
\end{align*}

\item If $\boldsymbol{\Sigma} \sim \text{Inv-Wishart}(a,\boldsymbol{\Psi})$, then
\begin{align*}
\mathbb{E}[\boldsymbol{\Sigma}^{-1}] &= a\boldsymbol{\Psi}^{-1} \\
\mathbb{E}[\log|\boldsymbol{\Sigma}|] &= \log|\boldsymbol{\Psi}| - \sum_{j=1}^p \psi\left(\frac{a-p+j}{2}\right) - p \log 2 
\end{align*}
\end{itemize}
where $\psi(x)$ is the digamma function. Another useful rule is the law of iterated expectation, which helps in computing the expectations with respect to $q(\boldsymbol{\mu}^*_k,\boldsymbol{\Sigma}^{*}_k)$ since
\begin{equation*}
\mathbb{E}_{\boldsymbol{\mu},\boldsymbol{\Sigma}}[f(\boldsymbol{\mu},\boldsymbol{\Sigma})] = \mathbb{E}_{\boldsymbol{\Sigma}}\left[\mathbb{E}_{\boldsymbol{\mu}|\boldsymbol{\Sigma}}[f(\boldsymbol{\mu},\boldsymbol{\Sigma})|\boldsymbol{\Sigma}]\right];
\end{equation*}
for $(\boldsymbol{\mu},\boldsymbol{\Sigma})$ distributed according to $\text{G}(\boldsymbol{\mu}_0,\lambda_0,\nu_0,\boldsymbol{\Psi}_0)$, this yields
\begin{align*}
\mathbb{E}\left[ (\mathbf{x}-\boldsymbol{\mu})^\top\boldsymbol{\Sigma}^{-1}(\mathbf{x}-\boldsymbol{\mu}) \right] &= \mathbb{E}_{\boldsymbol{\Sigma}}\left[ \text{tr}\bigg( \boldsymbol{\Sigma}^{-1} \bigg( \frac{1}{\lambda_0}\boldsymbol{\Sigma}  + (\mathbf{x}-\boldsymbol{\mu}_0)(\mathbf{x}-\boldsymbol{\mu}_0)^\top  \bigg) \bigg) \right] \\ 
&=  \frac{p}{\lambda_0} + (\mathbf{x}-\boldsymbol{\mu}_0)^\top\mathbb{E}\left[\boldsymbol{\Sigma}^{-1}\right](\mathbf{x}-\boldsymbol{\mu}_0) \\
&= \frac{p}{\lambda_0} + (\mathbf{x}-\boldsymbol{\mu}_0)^\top \nu_0 \boldsymbol{\Psi}_0^{-1}(\mathbf{x}-\boldsymbol{\mu}_0).
\end{align*}

As a consequence of these results, closed expressions for the variational parameters at each iteration are available.
\begin{itemize}
\item $\tilde{\boldsymbol{\mu}}_k = \frac{\sum_{i=1}^n \mathbb{P}(Z_i = k)\mathbf{b}_i + \lambda_0\boldsymbol{\mu}_0}{\sum_{i=1}^n \mathbb{P}(Z_i = k) + \lambda_0} \quad,\, k = 1,\dotsc,T$

\item $\tilde\lambda_k = \lambda_0 + \sum_{i = 1}^n \mathbb{P}(Z_i = k) \quad,\, k = 1,\dotsc,T$

\item $\tilde \nu_k = \nu_0 + \sum_{i=1}^n\mathbb{P}(Z_i = k) \quad,\, k = 1,\dotsc,T$ 

\item $\tilde{\boldsymbol{\Psi}}_k = \boldsymbol{\Psi}_0 + \mathbf{S}_k + \frac{\sum_{i=1}^n \mathbb{P}(Z_i = k) \lambda_0 }{\sum_{i=1}^n \mathbb{P}(Z_i = k) + \lambda_0}(\tilde{\mathbf{y}}_k - \boldsymbol{\mu}_0)(\tilde{\mathbf{y}}_k - \boldsymbol{\mu}_0)^\top\quad,\, k = 1,\dotsc,T$

\item $\tilde\alpha_k = 1 + \sum_{i=1}^n\mathbb{P}(Z_i = k) \quad,\, k = 1,\dotsc,T-1$

\item $\tilde\beta_k = \frac{\tilde\alpha_0}{\tilde\beta_0} + \sum_{h>k}\sum_{i=1}^n\mathbb{P}(Z_i = h)\quad,\, k = 1,\dotsc,T-1$

\item
\small
\begin{equation*}
\begin{aligned}
\tilde\pi_{ik}
&=
\frac{
\exp\left\{
\begin{aligned}
&-\frac12 \Big[
\log|\tilde{\boldsymbol{\Psi}}_k|
- \sum_{j=1}^p \psi\!\left(\frac{\tilde \nu_k - p + j}{2}\right)
- p\log 2
+ \frac{p}{\tilde\lambda_k}  \\
&\qquad
+ (\mathbf{b}_i-\tilde{\boldsymbol{\mu}}_k)^\top
\tilde \nu_k \tilde{\boldsymbol{\Psi}}_k^{-1}
(\mathbf{b}_i-\tilde{\boldsymbol{\mu}}_k)
\Big]  \\
&\qquad
+ \psi(\tilde\alpha_k) - \psi(\tilde\alpha_k+\tilde\beta_k)
+ \sum_{h<k}\!\left[
\psi(\tilde\beta_h) - \psi(\tilde\alpha_h+\tilde\beta_h)
\right]
\end{aligned}
\right\}
}{
\sum_{k'=1}^T
\exp\left\{
\begin{aligned}
&-\frac12 \Big[
\log|\tilde{\boldsymbol{\Psi}}_{k'}|
- \sum_{j=1}^p \psi\!\left(\frac{\tilde \nu_{k'} - p + j}{2}\right)
- p\log 2
+ \frac{p}{\tilde\lambda_{k'}} \\
&\qquad
+ (\mathbf{b}_i-\tilde{\boldsymbol{\mu}}_{k'})^\top
\tilde \nu_{k'} \tilde{\boldsymbol{\Psi}}_{k'}^{-1}
(\mathbf{b}_i-\tilde{\boldsymbol{\mu}}_{k'})
\Big]  \\
&\qquad
+ \psi(\tilde\alpha_{k'}) - \psi(\tilde\alpha_{k'}+\tilde\beta_{k'})
+ \sum_{h<k'}\!\left[
\psi(\tilde\beta_h) - \psi(\tilde\alpha_h+\tilde\beta_h)
\right]
\end{aligned}
\right\}
}
\end{aligned}
\end{equation*}
\normalsize
for $i=1,\dots,n$ and $k=1,\dots,T$, with the convention $\psi(\tilde\alpha_T) - \psi(\tilde\alpha_T+\tilde\beta_T) = 0$, since $V_T = 1$.

\item $\tilde\alpha_0 = \alpha_0 + T - 1$

\item $\tilde\beta_0 = \beta_0 - \sum_{k=1}^{T-1}\left[\psi(\tilde\beta_k) - \psi(\tilde\alpha_k + \tilde\beta_k)\right]$

\end{itemize}

\subsection*{Variational distribution derivation for the streaming batch scenario}
Denote by $\eta^{(t-1)} = \left(\{\tilde{\boldsymbol{\mu}}_k^{(t-1)},\tilde\lambda_k^{(t-1)},\tilde \nu^{(t-1)}_k,\tilde{\boldsymbol{\Psi}}_k^{(t-1)}\}_{k=1}^T, \{ \tilde\alpha_k^{(t-1)},\tilde\beta_k^{(t-1)} \}_{k=1}^{T-1}\right)$ the variational parameters at time $t-1$ related to the atoms and stick-lengths variational densities, which constitute the priors for the model at time $t$, characterized by the following density
\begin{align*}
\pi(\bs \theta^{(t)},D_t) &\propto \prod_{k=1}^T \left(\frac{1}{(2\pi)^{p/2}|\boldsymbol{\Sigma}_k^*|^{1/2}}\right)^{\sum_{i=1}^n \mathcal{I}(Z_i = k)} \\
& \qquad\qquad \exp \left\{ -\frac{1}{2}\sum_{i=1}^{n}\mathcal{I}(Z_i = k)(\mathbf{b}_i-\boldsymbol{\mu}_k^*)^\top\boldsymbol{\Sigma}_{k}^{*-1}(\mathbf{b}_i-\boldsymbol{\mu}_k^{*}) \right\} \\
& \qquad\qquad (2\pi)^{-p/2}(\tilde\lambda_k^{(t-1)})^{p/2}|\boldsymbol{\Sigma}_k^*|^{-1/2} \\
& \qquad\qquad \exp\Big\{- \frac{\tilde\lambda_k^{(t-1)}}{2}(\boldsymbol{\mu}_k^*-\tilde{\boldsymbol{\mu}}_k^{(t-1)})^\top\boldsymbol{\Sigma}_k^{*-1}(\boldsymbol{\mu}_k^*-\tilde{\boldsymbol{\mu}}_k^{(t-1)}) \Big\}\\
& \qquad \qquad \frac{|\tilde{\boldsymbol{\Psi}}_k^{(t-1)}|^{\tilde \nu_k^{(t-1)}/2}}{2^{\tilde \nu_k^{(t-1)}p/2} \Gamma_p(\tilde \nu_k^{(t-1)}/2)}|\boldsymbol{\Sigma}_k^*|^{-(\tilde \nu_k^{(t-1)}+p+1)/2}\exp\Big\{ -\frac{1}{2}\text{tr}(\tilde{\boldsymbol{\Psi}}_k^{(t-1)}\boldsymbol{\Sigma}_k^{*-1}) \Big\} \\
& \qquad\qquad V_k^{\tilde \alpha_k^{(t-1)} + \sum_{i=1}^n \mathcal{I}(Z_i = k) - 1} (1-V_k)^{\tilde\beta_k^{(t-1)} + \sum_{i=1}^n \mathcal{I}(Z_i > k) - 1}.
\end{align*}
The variational approximation of the posterior is
\begin{equation*}
\pi(\bs \theta^{(t)} \mid D_t) \approx \prod_{k=1}^T q_t(\boldsymbol{\mu}_k^*,\boldsymbol{\Sigma}_k^*)\prod_{k=1}^{T-1}q_t(V_k)\prod_{i=1}^n q(Z_i) 
\end{equation*}
with 
\begin{itemize}
\item $q_t(\boldsymbol{\mu}_k^*,\boldsymbol{\Sigma}_k^*) = \text{G}(\tilde{\boldsymbol{\mu}}_k^{(t)},\tilde\lambda_k^{(t)},\tilde \nu_k^{(t)},\tilde{\boldsymbol{\Psi}}_k^{(t)})$ for $k = 1,\dotsc,T$
\item $q_t(V_k) = \text{Beta}(\tilde \alpha_k^{(t)},\tilde \beta_k^{(t)})$ for $k = 1,\dotsc,T-1$
\item $q(Z_i)$ derived as for the first batch, with the only difference that the new data yield different values of $\mathbf{b}_1,\dotsc,\mathbf{b}_n$, possibly with a different sample size $n$. 

\textit{Note that this formula can also be employed with different variational parameters obtained at subsequent iterations, allowing old cluster memberships to be adjusted in light of new data.}

\end{itemize}
The variational parameters at a generic time $t > 1$ are updated by the following equations
\begin{itemize}
\item $\tilde{\boldsymbol{\mu}}_k^{(t)} = \frac{\sum_{i=1}^n \mathbb{P}(Z_i = k)\mathbf{b}_i + \tilde\lambda_k^{(t-1)}\tilde{\boldsymbol{\mu}}_k^{(t-1)}}{\sum_{i=1}^n \mathbb{P}(Z_i = k) + \tilde\lambda_k^{(t-1)}} \quad,\, k = 1,\dotsc,T$

\item $\tilde\lambda_k^{(t)} = \tilde\lambda_k^{(t-1)} + \sum_{i = 1}^n \mathbb{P}(Z_i = k) \quad,\, k = 1,\dotsc,T$

\item $\tilde \nu_k^{(t)} = \tilde \nu_k^{(t-1)} + \sum_{i=1}^n\mathbb{P}(Z_i = k) \quad,\, k = 1,\dotsc,T$ 

\item $\tilde{\boldsymbol{\Psi}}_k^{(t)} = \tilde{\boldsymbol{\Psi}}_k^{(t-1)} + \mathbf{S}_k + \frac{\sum_{i=1}^n \mathbb{P}(Z_i = k) \tilde\lambda_k^{(t-1)} }{\sum_{i=1}^n \mathbb{P}(Z_i = k) + \tilde\lambda_k^{(t-1)}}(\tilde{\mathbf{y}}_k - \tilde{\boldsymbol{\mu}}_k^{(t-1)})(\tilde{\mathbf{y}}_k - \tilde{\boldsymbol{\mu}}_k^{(t-1)})^\top\quad,\, k = 1,\dotsc,T$

\item $\tilde\alpha_k^{(t)} = \tilde\alpha_k^{(t-1)} + \sum_{i=1}^n\mathbb{P}(Z_i = k) \quad,\, k = 1,\dotsc,T-1$

\item $\tilde\beta_k^{(t)} = \tilde\beta_k^{(t-1)} + \sum_{h>k}\sum_{i=1}^n\mathbb{P}(Z_i = h)\quad,\, k = 1,\dotsc,T-1$

\item $\tilde\pi_{ik}$ as for the first batch, but with the new data and the current values of the variational parameters.
\end{itemize}

\section{Additional details on the simulation study}
This section provides additional details on the simulation study described in Section 4 of the main manuscript.

The dataset consists of $1000$ observations simulated from a finite mixture of five bivariate Gaussian distributions. The component means are independently sampled from a bivariate Gaussian distribution, $\mathrm{N}_2(\mathbf{0},4^2 \mathbf{I}_2)$, while the component covariance matrices are sampled from a Wishart distribution, $\mathcal{W}_2(2,0.2\mathbf{I}_2)$. The mixing proportions are drawn from a Dirichlet distribution, $\mathrm{Dir}_5(10,\dotsc,10)$. The observations are then ordered according to their component membership, resulting in five groups of sizes $278$, $291$, $172$, $117$, and $142$, respectively. Consequently, dividing the ordered dataset into five batches of equal size ensures that each batch contains observations from at most two mixture components. Moreover, the chosen ordering ensures that the second component encountered is always a previously unobserved component.

\begin{figure}[t!]
    \centering
    \includegraphics[width=\textwidth]{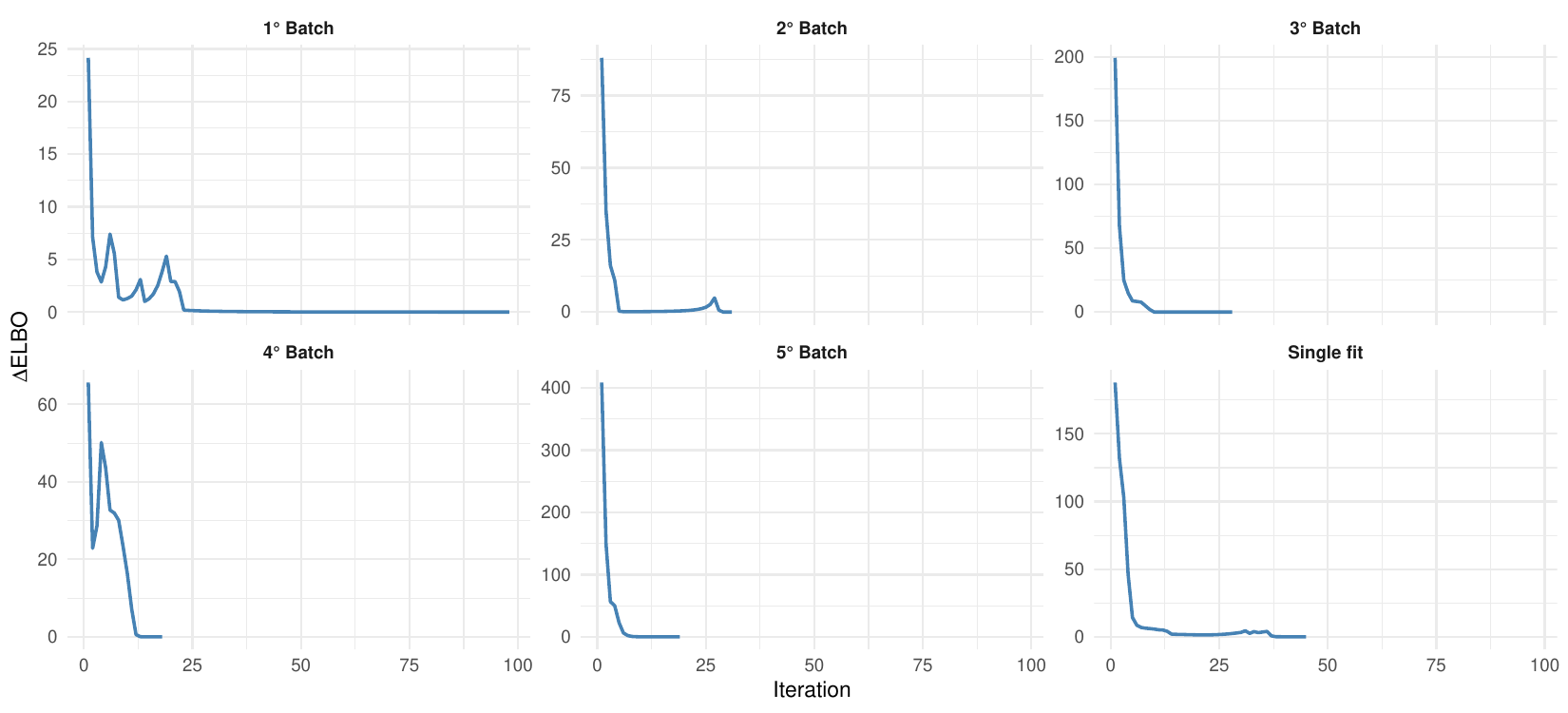}
    \caption{First differences of the ELBO across iterations. The first five panels correspond to the five batches of the sequential MFVB algorithm, while the last panel reports the results for the MFVB fit using the entire dataset simultaneously.}\label{fig:ELBOs}
\end{figure}

\begin{figure}[b!]
    \centering
    \includegraphics[width=\textwidth]{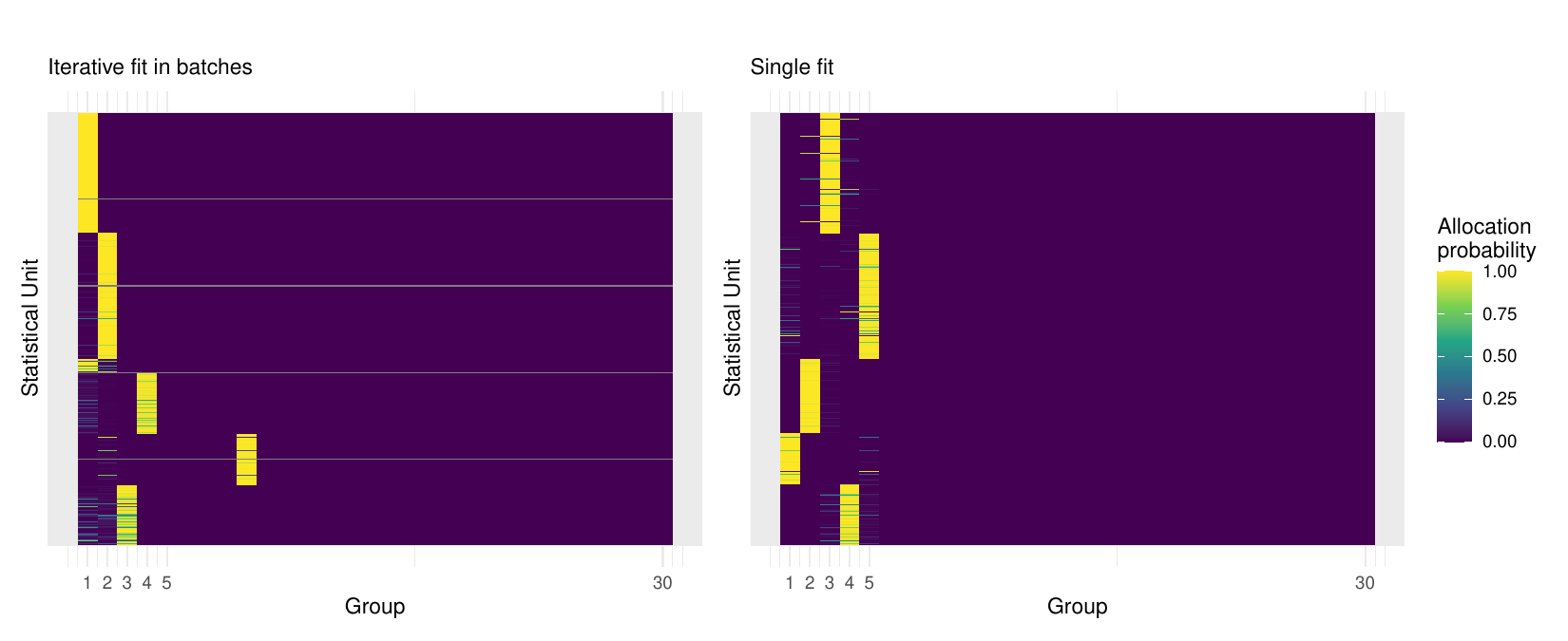}
    \caption{Variational allocation probabilities under the sequential and single-batch MFVB procedures. White stripes in the left panel indicate batch boundaries.} \label{fig:probs}
\end{figure}

We fit the proposed sequential MFVB algorithm using the same hyperparameter specification as in Equation (1) of the main manuscript, truncating the number of mixture components at $T=30$. For comparison, we also fit the MFVB approximation using the entire dataset simultaneously. Convergence is assessed by monitoring the ELBO traces across batches. Figure \ref{fig:ELBOs} displays the first differences of the ELBO within each batch. The first difference is omitted from each plot because its magnitude is typically much larger than that of the subsequent differences. Convergence is declared when the relative error between subsequent ELBO values falls below $10^{-5}$. 
In Figure \ref{fig:probs}, we display the variational distributions of the allocation variables $Z_1,\dotsc,Z_{1000}$ obtained using the two MFVB procedures. The white stripes in the left-hand plot indicate the boundaries between consecutive batches.

A small discrepancy between the two methods can be observed towards the end of the third batch, where only the last observations are assigned differently. These observations belong to a mixture component whose distribution has tails overlapping with those of a component identified in the first batch. Since the number of observations from this new component is still relatively small, the sequential algorithm does not gather sufficient evidence to identify it as a separate cluster and instead assigns these observations to the previously identified component. This does not occur in the subsequent batch, where the availability of additional observations provides stronger evidence for the existence of a new component, allowing the algorithm to identify it correctly.
Figure 4 of the main manuscript compares the fits obtained using the two variational methods with that obtained from an MCMC run. The latter is based on $2000$ iterations of the $\mathrm{NUSAMS(0,5,1)}$ algorithm of \citet{dahl2022sequentially}, with the first $1000$ iterations discarded as burn-in. Averaging over different replications, variational methods required approximately $0.04$ seconds to fit the model, while MCMC required $1.20$ seconds. All experiments were run on Fedora Linux $39$. 

The posterior point estimate of the partition is obtained by applying the algorithm of \citet{dahl2022search} to the MCMC draws of the cluster allocations, thereby identifying the partition that minimizes the posterior expected variation of information (VI) loss \citep{meilua2007comparing}. For the two variational approaches, the point estimates of the partition are instead obtained by maximizing the variational distributions of the allocation variables.

Table \ref{tab:allocation_comparison} reports the confusion matrices for the three approaches, using the original mixture component memberships as the ground truth. The estimated cluster labels are reordered to ensure correspondence with the true component labels. 
\begin{table}[t!]
\centering
\caption{Confusion matrices for the sequential MFVB, single-batch MFVB, and MCMC approaches. Rows correspond to the true mixture components, while columns indicate the estimated cluster assignments.}
\label{tab:allocation_comparison}
\begin{tabular}{rrrrr@{\hspace{1.5em}}rrrrr@{\hspace{1.5em}}rrrrr}
\toprule
\multicolumn{5}{c}{\textbf{Sequential MFVB}}
& \multicolumn{5}{c}{\textbf{Single-batch MFVB}}
& \multicolumn{5}{c}{\textbf{MCMC}}\\
\cmidrule(lr){1-5} \cmidrule(lr){6-10} \cmidrule(lr){11-15}
278 & 0 & 0 & 0 & 0 & 269 & 0 & 5 & 0 & 4 & 268 & 0 & 6 & 0 & 4\\
0 & 291 & 0 & 0 & 0 & 0 & 282 & 0 & 5 & 4 & 0 & 283 & 0 & 4 & 4\\
25 & 6 & 141 & 0 & 0 & 0 & 0 & 172 & 0 & 0 & 0 & 0 & 172 & 0 & 0\\
0 & 5 & 0 & 112 & 0 & 0 & 2 & 0 & 115 & 0 & 0 & 2 & 0 & 115 & 0\\
11 & 0 & 0 & 0 & 131 & 1 & 0 & 0 & 0 & 141 & 0 & 0 & 0 & 0 & 142\\
\bottomrule
\end{tabular}
\end{table}

\end{document}